\documentclass[letterpaper,journal]{IEEEtran}
\usepackage[switch]{lineno}
\def\mode{4}  
\def\redactionmode{2} 
\def\alttextmode{1} 
\usepackage{adjustbox}              
\usepackage{amsmath}
\usepackage{cite}					
\usepackage{cleveref}
\usepackage{comment}  				

\usepackage{enumitem}				
\usepackage{graphicx}
	\graphicspath{{./figures/}}		
\usepackage{multirow}				
\usepackage{tabularx} 				
\usepackage{threeparttable}
\usepackage{todonotes} 			
\usepackage{subfig}
\usepackage{soul} 					
\usepackage{xargs}    				
\usepackage[svgnames]{xcolor}			

\newcommand{\red}{}
\newcommand{\green}{}
\newcommand{\blue}{}

\newcounter{documentmode}
\includecomment{conf}  	
\newcommand{\setdocmode}{%
  \ifcase\number\value{documentmode}
	\renewcommand{\red}[1]{\color{red}##1\color{black}{}}
	\renewcommand{\green}[1]{\color{Green}##1\color{black}{}}
	\renewcommand{\blue}[1]{\color{blue}##1\color{black}{}}
  \or
    \usepackage{draftwatermark}
	\SetWatermarkScale{1.35}
	\SetWatermarkAngle{56}
	\SetWatermarkLightness{0.9}
	\SetWatermarkHorCenter{0.9\textwidth}
	\SetWatermarkVerCenter{0.7\textheight}
  \or
	\usepackage{draftwatermark}
	\SetWatermarkText{CONFIDENTIAL}
	\SetWatermarkScale{0.67}
	\SetWatermarkAngle{56}
	\SetWatermarkLightness{0.9}
	\SetWatermarkHorCenter{0.6\textwidth}
	\SetWatermarkVerCenter{0.6\textheight}
  \or
	\usepackage{draftwatermark}
	\SetWatermarkText{Pre-Publication}
	\SetWatermarkScale{2.67}
	\SetWatermarkAngle{56}
	\SetWatermarkLightness{0.9}
	\SetWatermarkHorCenter{0.6\textwidth}
	\SetWatermarkVerCenter{0.6\textheight}
  \else
    \excludecomment{conf}
  \fi
}

\newcounter{redmode}
\includecomment{2Detailed}			
\includecomment{Uncritical}			
\includecomment{2SaveSpace}			
\includecomment{IfMustDelete}			
\newcommand{\redact}{%
  \ifcase\number\value{redmode}
    \includecomment{2Detailed}
    \includecomment{Uncritical}
    \includecomment{2SaveSpace}
    \includecomment{IfMustDelete}
  \or
    \excludecomment{2Detailed}
    \includecomment{Uncritical}
    \includecomment{2SaveSpace}
    \includecomment{IfMustDelete}
  \or
    \excludecomment{2Detailed}
    \excludecomment{Uncritical}
    \includecomment{2SaveSpace}
    \includecomment{IfMustDelete}
  \or
    \excludecomment{2Detailed}
    \excludecomment{Uncritical}
    \excludecomment{2SaveSpace}
    \includecomment{IfMustDelete}
  \or
    \excludecomment{2Detailed}
    \excludecomment{Uncritical}
    \excludecomment{2SaveSpace}
    \excludecomment{IfMustDelete}
  \fi
}
\redact

\newcounter{alttxtmode}
\includecomment{TextA}			
\includecomment{TextB}			
\newcommand{\alttext}{%
  \ifcase\number\value{alttxtmode}
    \includecomment{TextA}
    \includecomment{TextB}
  \or
    \excludecomment{TextA}
    \includecomment{TextB}
  \or
    \includecomment{TextA}
    \excludecomment{TextB}
  \or
    \excludecomment{TextA}
    \excludecomment{TextB}
  \fi
}
\alttext

\usepackage{siunitx}
\usepackage{pifont}
\usepackage{booktabs}

\usepackage{amsfonts}
\usepackage{tikz}
\usetikzlibrary{circuits.ee.IEC, positioning}

\usepackage[acronym]{glossaries} 

\newacronym{am}{AM}{Amplitude Modulation}
\newacronym{asd}{ASD}{Autism Spectrum Disorder}
\newacronym{at}{AT}{Adaptive Tracking}
\newacronym{bw}{BW}{Baseline Wanderer}
\newacronym{bpm}{BPM}{Breath per Minute}
\newacronym{bvp}{BVP}{Blood Volume Pulse}
\newacronym{cemd}{CEMD}{Complex Empirical Mode Decomposition}
\newacronym{co}{CO}{Count Origin}
\newacronym{cosf}{TDCO}{Time Domain - Count Origin}
\newacronym{costf}{COSTF}{Count Origin - Smart and Time Fusion}
\newacronym{cwt}{CWT}{Continuous Wavelet Transform}
\newacronym{der}{DER}{Detection Error Rate}
\newacronym{df}{DF}{Dominant Frequency}
\newacronym{dfsf}{SFFDP}{Smart Fusion of Frequency Domain Peak}
\newacronym{dwt}{DWT}{Discrete Wavelet Transform}
\newacronym{ecg}{ECG}{Electrocardiography}
\newacronym{skin_eda}{EDA}{Electrodermal activity} 
\newacronym{eeg}{EEG}{Electroencephalogram}
\newacronym{emd}{EMD}{Empirical Mode Decomposition}
\newacronym{emg}{EMG}{Electromyography}
\newacronym{eog}{EOG}{Electrooculogram}
\newacronym{ews}{EWS}{Early Warning Score}
\newacronym{fft}{FFT}{Fast Fourier Transformation}
\newacronym{fm}{FM} {Frequency Modulation}
\newacronym{gsr}{GSR}{Galvanic Skin Response}
\newacronym{hf}{HF}{High Frequency}
\newacronym{hr}{HR}{Heart Rate}
\newacronym{hrv}{HRV}{Heart rate variability}
\newacronym{ibi}{IBI}{Inter beat interval}
\newacronym{ica}{ICA}{Independent Component Analysis}
\newacronym{iir}{IIR}{Infinite Impulse Response}
\newacronym{imf}{IMF}{Intrinsic Mode Function}
\newacronym{knn}{KNN}{k-nearest neighbour}
\newacronym{lda}{LDA}{Linear Discriminant Analysis}
\newacronym{led}{LED}{light emitting diode}
\newacronym{lms}{LMS}{Least Mean Square}
\newacronym{lf}{LF}{low frequency}
\newacronym{ma}{MA}{Movement Artifact}
\newacronym{mad}{MAD}{Mean Absolute Deviation} 
\newacronym{mar}{MAR}{Motion Artifact Removal} 
\newacronym{mimic}{MIMIC}{Multi-parameter Intelligent Monitoring for Intensive Care}
\newacronym{nlms}{NLMS}{Normalized Least Mean Square}
\newacronym{n2n}{N2N}{normal-to-normal}
\newacronym{pd}{PD}{Peak Detection}
\newacronym{pdsf}{TDPD}{Time Domain Peak Detection}
\newacronym{ppe}{PPE}{Peak to Peak Error}
\newacronym{ppg}{PPG}{Photoplethysmogram}
\newacronym{ptt}{PTT}{Pulse transit time}
\newacronym{rls}{RLS}{ Recursive Least Square}
\newacronym{rms}{RMS}{ Root Mean Square}
\newacronym{rmse}{RMSE}{Root Mean Square Error}
\newacronym{rr}{RR}{Respiratory Rate}
\newacronym{rrsv}{RRSV}{Repeated Random Sub-Sampling Validation}
\newacronym{sam}{SAM}{Self-Assessment Manikin}
\newacronym{saews}{SA-EWS}{Self-Aware Early Warning Score}
\newacronym{sart}{SART}{sustained attention to response test}
\newacronym{sfu}{SFU}{Smart Fusion}
\newacronym{scl}{SCL}{Skin Conductance Level}
\newacronym{scr}{SCR}{Skin Conductance Response}
\newacronym{sigvm}{SigVM}{Signal Vector Magnitude}
\newacronym{skt}{SKT}{Skin Temperature}
\newacronym{std}{STD}{Standard Deviation }
\newacronym{svd}{SVD}{Singular Value Decomposition }
\newacronym{tfu}{TFU}{Temporal Fusion } 
\newacronym{vfcdm}{VFCDM} {Variable Frequency Complex Demodulation}
\newacronym{whs}{WHS}{Wearable Health-care Systems}

\newacronym{ai}{AI}{Artificial Intelligence}
\newacronym{ann}{ANN}{Artificial Neural Network}
\newacronym{bpn}{BPN}{Back-Propagation Neural Network}
\newacronym{bpnn}{BPNN}{back-propagation neural network}
\newacronym{cart}{CART}{Classification And Regression Tree}
\newacronym{cnn}{CNN}{Convolutional Neural Network}
\newacronym{flop}{FLOP}{Floating Point Operation}
\newacronym{icnn}{ICNN}{Iterative Convolutional Neural Network}
\newacronym{ldf}{LDF}{Linear Discriminant Function}
\newacronym{mcs}{MCS}{Multiple Classifier System}
\newacronym{ml}{ML}{Machine Learning}
\newacronym{nn}{NN}{Neural Network}
\newacronym{nb}{NB}{Naive Bayesian}
\newacronym{rsvm}{RSVM}{Reputation-driven Support Vector Machine }
\newacronym{svm}{SVM}{Support Vector Machine}
\newacronym{ucnn}{$\mu$CNN}{Micro CNN}

\newacronym{brs}{BRS}{Bipolar Resistive Switch-based logic}
\newacronym{cnf}{CNF}{Conjunctive Normal Form}
\newacronym{crs}{CRS}{Complementary Resistive Switch-based logic}
\newacronym{dnf}{DNF}{Disjunctive Normal Form}
\newacronym{fpm}{FPM}{Forward Polarized Memristor}
\newacronym{hfo}{$HfO_x$}{Hafnium Oxide}
\newacronym{hrs}{HRS}{High Resistance State}
\newacronym{imc}{IMC}{In-Memory Computation}
\newacronym{imply}{IMPLY}{Material Implication}
\newacronym{imp}{IMP}{In-Memory Processing}
\newacronym{lim}{LIM}{Logic in Memory}
\newacronym{lrs}{LRS}{Low Resistance State}
\newacronym{ltg}{LTG}{Logic Threshold Gate}
\newacronym{magic}{MAGIC}{Memristor-Aided Logic}
\newacronym{mecoins}{Me-Coin}{Memristor-based Computation In-memory}
\newacronym{pcm}{PCM}{Phase Change Memory}
\newacronym{pim}{PIM}{Processing in Memory}
\newacronym{reram}{ReRAM}{Resistive Random Access Memory}
\newacronym{rpm}{RPM}{Reversely Polarized Memristor}
\newacronym{sdc}{SDC}{Self Directed Channel}
\newacronym{stt}{STT}{Spin Transfer Torque}
\newacronym{tao}{$TaO_x$}{Tantalum Oxide}
\newacronym{tio}{$TiO_2$}{Titanium dioxide}
\newacronym{vteam}{VTEAM}{Voltage-controlled ThrEshold Adaptive Memristor}

\newacronym{aco}{ACO}{Autonomous Cooperating Object}
\newacronym{afdd}{AFDD}{Automated Fault Detection and Diagnostic}
\newacronym{ca}{CA}{Continuous Average}
\newacronym{cah}{CAH}{Context-Aware Health Monitoring}
\newacronym{cam}{CCAM}{Confidence-based Context-Aware condition Monitoring}
\newacronym{csa}{CSA}{Computational Self-Awareness}
\newacronym[plural=DABs,longplural={Discrete Average Blocks}]{dab}{DAB}{Discrete Average Block}
\newacronym[plural=KPNs,longplural={Kahn Process Networks}]{kpn}{KPN}{Kahn Process Networks} 
\newacronym{mape-k}{MAPE-K}{Monitor-Analyze-Plan-Execute over a shared Knowledge}
\newacronym[plural=MoCs,longplural={Models of Computation}]{moc}{MoC}{Model of Computation}
\newacronym{oda}{ODA}{Observe-Decide-Act}
\newacronym{pca}{PCA}{Principal Component Analysis}
\newacronym{rosa}{RoSA}{Research on Self-Awareness}
\newacronym{sa}{SA}{Self-Aware}
\newacronym{saness}{SA}{Self-Awareness}
\newacronym{sahm}{SAHM}{Self-Aware Health Monitoring}
\newacronym{samba}{SAMBA}{Self-Aware health Monitoring and Bio-inspired coordination for distributed Automation systems}
\newacronym{selphys}{SelPhyS}{Self-aware cyber-Physical System}
\newacronym{sh}{SH}{State Handler}
\newacronym{som}{SOM}{Self-Organizing Map}

\newacronym{c-s}{CAS}{Compare-and-Swap}
\newacronym{cps}{CPS}{Cyber-Physical System}
\newacronym{cpps}{CPPS}{Cyber-Physical Production System}
\newacronym{dsr}{DSR}{Down-Sampling Rate}
\newacronym{dum}{DuM}{Device under Monitoring}
\newacronym{es}{ES}{Embedded System}
\newacronym{LD}{LD}{low-discrepancy}
\newacronym{mes}{MES}{Manufacturing Execution System}
\newacronym{sc}{SC}{Stochastic Computing}
\newacronym{sos}{SoS}{System of Systems}
\newacronym{suo}{SuO}{System under Observation}

\newacronym{abi}{ABI}{Application Binary Interface}
\newacronym{adc}{ADC}{Analog-to-Digital Converter}
\newacronym{aes}{AES}{Advanced Encryption Standard}
\newacronym{alu}{ALU}{Arithmetic Logic Unit}
\newacronym{api}{API}{Application Programming Interface}
\newacronym{asic}{ASIC}{Application Specific Integrated Circuit}
\newacronym{asoc}{ASOC}{Autonomic System-on-Chip platform}
\newacronym{axi}{AXI}{Advanced eXtensible Interface Bus}
\newacronym{bram}{BRAM}{Block Random Access Memory}
\newacronym{cdt}{CDT}{C/C++ Development Tooling}
\newacronym{clb}{CLB}{Configuarable Logic Block}
\newacronym{cmos}{CMOS}{Complementary Metal-Oxide Semiconductor}
\newacronym{cp}{CP}{Clock Pulse}
\newacronym{cpi}{CPI}{Cycles Per Instruction}
\newacronym{cpu}{CPU}{Central Processing Unit} 
\newacronym{cpsoc}{CPSoC}{Cyber-Physical System-on-Chip}
\newacronym{cu}{CU}{Compute Unit}
\newacronym{cuda}{CUDA}{Compute Unified Device Architecture}
\newacronym{dac}{DAC}{Digital to Analog Converter}
\newacronym{ddr3}{DDR3}{Double Data Rate}
\newacronym{dff}{DFF}{Data Flip-Flop}
\newacronym{dll}{DLL}{Delay Locked Loop}
\newacronym{dmr}{DMR}{Dual Modular Redundancy}
\newacronym{dram}{DRAM}{Dynamic Random Access Memory}
\newacronym{dsd}{DSD}{Digital Synchronous Detection}
\newacronym{dsp}{DSP}{Digital Signal Processor}
\newacronym{dt}{DigiTime}{}
\newacronym{dvfs}{DVFS}{Dynamic Voltage and Frequency Scaling}
\newacronym{eda}{EDA}{Electronic Design Automation}
\newacronym{fdc}{FDC}{Frequency-to-Digital Converter}
\newacronym{fifo}{FIFO}{First In First Out}
\newacronym{fpga}{FPGA}{Field Programmable Gate Array}
\newacronym{gds}{GDS}{Global Data Share}
\newacronym{gnulgpl}{GNU LGPL}{GNU Lesser General Public Licence} 
\newacronym{gpgpu}{GPGPU}{General Purpose Graphics Processing Unit}
\newacronym{gpr}{GPR}{General Purpose Register}
\newacronym{gpu}{GPU}{Graphics Processing Unit}
\newacronym{gro}{GRO}{Gated Ring Oscillator}
\newacronym{io}{IO}{Input-Output}
\newacronym{hamsoc}{HAMSoC}{Hierarchical Agent Monitoring System-on-Chip}
\newacronym{hdl}{HDL}{Hardware Description Language}
\newacronym{hmp}{HMP}{Heterogeneous Multi-Processor}
\newacronym{ic}{IC}{Integrated Circuit}
\newacronym{icap}{ICAP}{Internal Configuration Access Port}
\newacronym[longplural={Intellectual Properties}]{ip}{IP}{Intellectual Property}
\newacronym{isa}{ISA}{Instruction Set Architecture}
\newacronym{lds}{LDS}{Local Data Share}
\newacronym{lru}{LRU}{Least Recently Used}
\newacronym{lsb}{LSB}{Least-Significant Bit}
\newacronym{lsu}{LSU}{Load Store Unit}
\newacronym{lut}{LUT}{Look Up Table}
\newacronym{mash}{MASH}{Multi-Stage Noise-Shaping}
\newacronym{mems}{MEMS}{Micro-Electro-Mechanical Systems}
\newacronym{miaow}{MIAOW}{Many-core Integrated Accelerator Of deepwater/Wisconsin}
\newacronym{mosfet}{MOSFET}{Metal Oxide Semiconductor Field Effect Transistor}
\newacronym{mpsoc}{MPSoC}{Multi-Processor System-on-Chip}
\newacronym{mshr}{MSHR}{Miss Status Holding/Handling Register}
\newacronym{noc}{NoC}{Network-on-Chip}
\newacronym{opencl}{OpenCL}{Open Computing Language}
\newacronym{ocn}{OCN}{On-Chip Network}
\newacronym{pcb}{PCB}{Printed Circuit Board}
\newacronym{pcie}{PCIe}{Peripheral Component Interconnect Express}
\newacronym{pl}{PL}{Programmable Logic}
\newacronym{pli}{PLI}{Verilog Programming Language Interface}
\newacronym{pll}{PLL}{Phase-Locked Loop}
\newacronym{ps}{PS}{Processing System}
\newacronym{pv}{PV}{Process Variation}
\newacronym{qoe}{QoE}{Quality of Experience}
\newacronym{qos}{QoS}{Quality of Service}
\newacronym{ram}{RAM}{Random Access Memory} 
\newacronym{risc}{RISC}{Reduced Instruction Set Computer}
\newacronym{riscv}{RISC-V}{Reduced Instruction Set Computing - V}
\newacronym{rtl}{RTL}{Register-Transfer Level}
\newacronym{sdk}{SDK}{Software Development Kit}
\newacronym{seec}{SEEC}{SElf-awarE Computing}
\newacronym{sgpr}{SGPR}{Scalar General Purpose Register}
\newacronym{si}{SI}{Southern Island}
\newacronym{simd}{SIMD}{Single Instruction Multiple Data}
\newacronym{simf}{SIMF}{Single Instruction Multiple Floating point}
\newacronym{sm}{SM}{Streaming Multiprocessor}
\newacronym{snr}{SNR}{Signal to Noise Ratio}
\newacronym[plural=SoCs,firstplural=Systems on Chip (SoCs)]{soc}{SoC}{System-on-Chip}
\newacronym{spared}{SPARED}{Self-aware PArtial Reconfiguration architecture for Edge Devices}
\newacronym{spice}{SPICE}{Simulation Program With Integrated Circuit Emphasis}
\newacronym{tad}{TAD}{Time \gls{adc}}
\newacronym[plural=TDCs,longplural={Time-to-Digital Converters}]{tdc}{TDC}{Time-to-Digital Converter}
\newacronym{tq}{TQ}{Time-Quantizer}
\newacronym{uart}{UART}{Universal Asynchronous Receiver/Transmitter}
\newacronym{vcdu}{VCDU}{Voltage Controlled Delay Unit}
\newacronym{vco}{VCO}{Voltage Controlled Oscillator}
\newacronym{vga}{VGA}{Video Graphics Array}
\newacronym{vhdl}{VHDL}{Very High Speed Integrated Circuit Hardware Description Language}
\newacronym{vlsi}{VLSI}{Very Large Scale Integration}
\newacronym{vgpr}{VGPR}{Vector General Purpose Register}
\newacronym{xilffs}{XILFFS}{Generic Fat File System Library}

\newacronym{amd}{AMD}{Advanced Micro Devices}
\newacronym{beol}{BEOL}{Back End Of Line}
\newacronym{cad}{CAD}{Computer-Aided Design}
\newacronym{cas}{CAS}{Circuits and Systems}
\newacronym{dfa}{DFA}{Discriminant Function Analysis} 
\newacronym{eu}{EU}{European Union}
\newacronym{fdd}{FDD}{fault detection and diagnostic}
\newacronym{fefet}{FeFET}{Ferroelectric Field Effect Transistor}
\newacronym{feline}{FeLINe}{FeFET Logic IN mEmory}
\newacronym[plural=FoMs,longplural={Figures of Merit}]{fom}{FoM}{Figure of Merit}
\newacronym{ga}{GA}{Genetic Algorithm}
\newacronym{hipeac}{HiPEAC}{High Performance and Embedded Architecture and Compilation}
\newacronym{hp}{HP}{Hewlett Packard}
\newacronym{hqp}{HQP}{Highly Qualified People}
\newacronym{hvac}{HVAC}{Heating, Ventilation and Air Conditioning}
\newacronym{ibm}{IBM}{International Business Machines corporation}
\newacronym{ict}{ICT}{Institute for Computer Technology}
\newacronym{iot}{IoT}{Internet of Things}
\newacronym{nda}{NDA}{Non-Disclosure Agreement}
\newacronym{nvp}{NVP}{Non-Volatile Processor}
\newacronym{oecd}{OECD}{Organization for Economic Cooperation and Development}
\newacronym{rd}{R\&D}{Research and Development}
\newacronym{rmsdd}{RMSDD}{Root-Mean Square of Successive Differences}
\newacronym{sdnn}{SDNN}{Standard Deviation Normal-to-Normal-Intervals}
\newacronym{soa}{SoA}{State-of-the-Art}
\newacronym{tsmc}{TSMC}{Taiwan Semiconductor Manufacturing Company}
\newacronym{tvlsi}{TVLSI}{Transactions on Very Large Scale Integration}

\newacronym{mac}{MAC}{multiply–accumulate}
\newacronym{pia}{PIA}{Processing-In-Array}
\newacronym{felix}{FELIX}{Fast
and Energy-efficient Logi}
\newacronym{tmsl}{TMSL}{Three Memristor Stateful Logic}
\newacronym{sixor}{SIXOR}{Single-cycle
In-memristor XOR}
\newacronym{1m1s}{1M1S}{One Memristor One
Switch}
\newacronym{ispva}{ISPVA}{Incremental Step Pulse with Verify Algorithm}
\newacronym{ecm}{ECM}{Electrochemical metallization}
\newacronym{c2c}{C2C}{Cycle-to-Cycle}
\newacronym{d2d}{D2D}{Device-to-Device}

\usepackage{placeins}

\definecolor{Gray}{gray}{0.9}
\usepackage[table]{xcolor}
\definecolor{skyblue}{RGB}{135,206,235}
\definecolor{lightred}{RGB}{255,120,120}

\begin{document}

\title{Ultra-Low-Latency  Memristive Stateful Adder 
}
\author{Gulafshan, Fabian Seiler and Nima TaheriNejad \\
\textsc{EclectX} Team, Heidelberg University, Germany \\
\{gulafshan, fabian.seiler, nima.taherinejad\}@ziti.uni-heidelberg.de}

\maketitle

\begin{abstract}

Stateful memristive logic enables computation directly within RRAM crossbar arrays, but architectural constraints limit computational efficiency. Reducing latency requires exploiting crossbar-level and algorithm-level parallelism, including reducing the number of logic operations. 
This work presents two low-latency stateful memristive ripple-carry adders that combine crossbar-level parallelism using novel minority-logic primitives. 
A generalized multi-output minority primitive generates identical outputs in a single operation, eliminating additional copy operations while increasing the operating-voltage margin. 
A weighted dual-output five-input minority primitive exploits distinguishable low-resistance states to compute the complemented carry of a two-bit adder in one operation. These primitives enable two (N)-bit adder architectures with latencies of (2N+3) and (N+4) steps, respectively, using (7N+1) memristors. The proposed adders achieve up to 91.7\% and 94.1\% lower latency for 8-bit and 64-bit addition, respectively, compared to the 
state-of-the-art memristive adders. Circuit-level LTspice simulations using a realistic model, MemSim+ which is fitted to experimentally measured electrochemical metallization memristor characteristics, validate the functionality of the proposed adders. Variation analyses show the effects of resistance-state and switching-threshold variations and demonstrate the potential of the proposed multi-output minority logic to improve the operating-voltage margin and, consequently, logic fidelity in the considered technology. These results establish a promising approach to reducing stateful memristive adder latency.

\end{abstract}
\glsresetall
\section{Introduction}\label{sec:intro}

The theoretical foundation of memristors was introduced by Chua in 1971~\cite{Chua1971MM}, while the first practical implementation was demonstrated by Hewlett-Packard (HP) in 2008~\cite{Strukov2008TheMM}. Memristors are two-terminal devices whose resistance depends on the history of the applied voltage or current and remains non-volatile after power removal, making them promising candidates for resistive random-access memory (RRAM)~\cite{zahoor2020resistive}. Their~\gls{beol} compatibility with CMOS processes further enables integration with conventional fabrication technologies. Beyond memory, memristors have attracted significant interest in~\gls{imc}, where computation is performed directly within memory arrays, reducing data movement and mitigating the von Neumann bottleneck~\cite{zidan2018future}. Memristive devices have consequently been explored for neural networks~\cite{huang2020global, yu2023cnn, horvath2024deep}, neuromorphic and brain-inspired computing~\cite{xu2023locally, xu2023hodgkin, wang2023complementary, guo2023pruning,xu2023extreme}, and digital and analog computation~\cite{papandroulidakis2017crossbar, tolba2019memristor, lehtonen2009stateful, huang2016reconfigurable}.

Among~\gls{imc} approaches, stateful logic is a resistance–resistance (R–R) logic, in which logic operations are performed directly on the resistance states of memristive devices, typically using~\gls{hrs} and~\gls{lrs} to represent logic `0' and `1', respectively~\cite{zahoor2020resistive,lehtonen2009stateful, borghetti2010logic, 23_TaheriNejad2021SIXOR, gupta2018felix, kvatinsky2014magic}. Several (R-R) stateful logic families, including~\gls{imply},~\gls{magic}, and~\gls{felix}, have been developed for logic and arithmetic operations~\cite{lehtonen2009stateful, borghetti2010logic, kvatinsky2014magic, gupta2018felix}. In contrast, R–V (resistance–voltage) majority logic has been explored for low-latency IMC arithmetic using three-input majority and NOT operations~\cite{reuben2020MajorityR-V}. A separate ferroelectric-memory-based majority-logic patent has demonstrated 3-input and 5-input majority operations for an IMC adder~\cite{Manipatruni2021Majority}. Inspired by these low-latency approaches, this work presents the first minority-logic-based stateful (R–R) memristive adder. Since direct three-input majority is unavailable in the stateful R–R framework, the required majority operations are reformulated using minority and NOT functions.
The proposed design targets low latency through parallelism at both the crossbar and logic levels: bit positions are mapped to separate partitions for concurrent execution, while carry generation is accelerated to initiate computation at subsequent positions as early as possible. To achieve parallelism at the logic level, we introduce a generalized $M$-output, $N$-input minority architecture that generates multiple identical outputs in a single computational step, reducing COPY overhead while also increasing the operating-voltage margin compared with single-output FELIX minority logic~\cite{gupta2018felix}.

We further exploit experimentally demonstrated multiple distinguishable LRSs levels in practical memristive devices~\cite{zahoor2020resistive, perez2021multilevel, CHAI2025168181, Liu_2025, zulfiqar2026energy, wang2026characteristics, prajapati2026validating}. 
Although these resistance levels represent the same binary state ‘1’, their different conductance values enable weighted logic operations. Based on this principle, we propose a weighted dual-output five-input minority primitive, $\mathrm{Min5\_2}^{*}$, that directly computes the complemented carry of a two-bit adder in a single computational step.
The proposed 8-bit adders combine these proposed minority primitives along with FELIX minority~\cite{gupta2018felix} and MAGIC-NOT~\cite{kvatinsky2014magic} operations and partition-based parallel execution, and are extendable to $N$ bits.
Finally, we evaluate the variability tolerance of the proposed adders under memristive variations and analyze the potential for improving logic fidelity.
The main contributions of this work are summarized as follows:

\begin{itemize}

\item A generalized $\mathrm{MinN\_M}$ primitive that generates $M$ identical outputs in one computational step, reducing COPY overhead and, and improves operating-voltage margin.

\item A novel $\mathrm{Min5\_2}^{*}$ primitive that exploits an additional LRS level to compute the complemented carry of a 2-bit adder in one step.

\item Two ultra-low-latency 8-bit stateful memristive adder, extendable to $N$ bits.

\item Comprehensive variability analysis of the proposed adders under resistance-state variations of up to 30\% and threshold variations of up to 6\%.
\item  Analysis of logic-fidelity improvement through operating-voltage-margin enhancement using the proposed multi-output minority primitive ($\mathrm{MinN\_M}$) and memristor technologies with higher ($R_{\mathrm{off}}/R_{\mathrm{on}}$) ratios.

\end{itemize}

The remainder of this paper is organized as follows.
\Cref{sec:literature_review} reviews existing stateful logic and memristive adders.
\Cref{sec:design_methodology} presents the design methodology of the proposed logic primitives.
\Cref{sec:proposed_adder} describes the proposed adder algorithms, followed by circuit-level simulations in \Cref{sec:cl_sim}. \Cref{sec:comp} compares the proposed designs with the \gls{soa} and discusses practical considerations. Finally, \Cref{sec:conclusion} presents the conclusions.

\begin{table}[t]
\caption{Comparison of Stateful Logic Families in Terms of Computational Steps per Operation
}
\label{tab:stateful_logic}
\centering
\tiny
\setlength{\tabcolsep}{2pt}
\renewcommand{\arraystretch}{0.9}
\resizebox{0.9\columnwidth}{!}{%
\begin{tabular}{lcccccccc}
\toprule
\textbf{Logic Family} &
\textbf{NOT} &
\textbf{NOR} &
\textbf{NAND} &
\textbf{OR} &
\textbf{AND} &
\textbf{XOR} &
\textbf{Min} &
\textbf{Maj} \\
\midrule
IMPLY & 1 & 3 & 2 & 2 & 3 & 7 & 8 & 9 \\
MAGIC & 1 & 1 & 1 & 1 & 1 & 5 & 6 & 5 \\
FELIX & -- & 1 & 1 & 1 & 2 & 2 & 1 & 2 \\
\bottomrule
\end{tabular}
}
\end{table}

\section{Literature Review}\label{sec:literature_review}

\subsection{Stateful Logic and Adder Design}\label{sec:logics}
The first stateful logic operation was~\gls{imply}~\cite{lehtonen2009stateful, borghetti2010logic}, which became a foundational memristive logic paradigm owing to its simplicity and crossbar compatibility. However,~\gls{imply} requires an external resistor, and its basic operations involve multiple sequential cycles, resulting in higher computational latency~\cite{lehtonen2009stateful, borghetti2010logic}. \gls{magic}~\cite{kvatinsky2014magic} eliminated the external resistor and enabled single-cycle NOR and NOT operations, although reliable NOR operation imposes specific memristor requirements~\cite{NIMP_OR}. \gls{tmsl} subsequently enabled single-cycle AND and NAND operations but, like~\gls{imply}, requires an external resistor and voltage source~\cite{huang2016reconfigurable}. \gls{felix} provides another resistor-free, crossbar-compatible logic family with low-latency operations~\cite{gupta2018felix}, including minority logic, which is also utilized in the proposed architectures.
The cycle counts of the principal stateful operations supported by these logic families are summarized in~\Cref{tab:stateful_logic}.
The table highlights the low cycle cost of FELIX minority logic, motivating its use as the basis for reducing the sequential operations required for adder.
Several stateful adders have subsequently been developed using these logic families. IMPLY-based serial adders are among the most extensively studied, with reported latencies of 18 steps for a 1-bit full adder~\cite{Seiler2025IMPLYAdder} and 
14$N$ steps for $N$-bit addition~\cite{35_Karimi}. Semi-serial, semi-parallel, and parallel topologies reduce this sequential latency through partial parallelization~\cite{31_SemiSerial,36_Rohani_Semi-parallel,35_Karimi}. A parallel architecture reported in~\cite{45_Jiang2023} achieves $N+9$ steps but requires dedicated peripheral circuitry for each bit, increasing implementation complexity. 

MAGIC-based adders provide another approach to low-latency stateful addition. Scheme~1 and Scheme~2 exploit parallelism, with Scheme~2 improving both area and latency over Scheme~1~\cite{Scheme2}. The synthesis-based SIMPLER \cite{SIMPLER} framework demonstrates  automated mapping for arithmetic circuit implementation, while the more recent MFA architecture achieves a latency of $7N+4$ steps~\cite{NanditMagic}. Compared with IMPLY-based designs, these approaches demonstrate reduced latency but require higher memristor counts.

Beyond IMPLY and MAGIC, OR--NOR~\cite{47_Siemon2019} and NOR--NOT~\cite{60_cheng2019functional} have explored alternative stateful operations for latency reduction. The SIXOR-based full adder~\cite{23_TaheriNejad2021SIXOR} achieves 18 steps for 8-bit addition. However, its realization relies on TMSL logic, which uses an opposite state-to-logic mapping, with LRS representing logic 0 and HRS representing logic 1, and requires complex circuitry for crossbar implementation. The adder in~\cite{Roya2025HighSpeed} further builds on SIXOR and employs additional state-correction operations between computational stages, increasing its implementation complexity.

FELIX supports minority-logic-based computation, with the sum and carry obtained through OR–NAND and minority–NOT sequences, respectively~\cite{gupta2018felix}.
In contrast, majority-logic-based R--V approaches achieve low latency using voltage-represented outputs~\cite{reuben2020MajorityR-V}, whereas the present work targets fully stateful R--R computation.

Existing stateful adders trade off latency, memristor count, and implementation complexity, with performance also depending on the underlying logic family and its state-management requirements. These limitations motivate the proposed architecture, which combines partition-based crossbar parallelism with low-latency minority logic while preserving input and output states. The proposed logic primitives are presented in the following section.
\section{ Design Methodology}\label{sec:design_methodology}

\begin{figure}[!tb] 
\centering
\includegraphics[width=0.75\columnwidth]{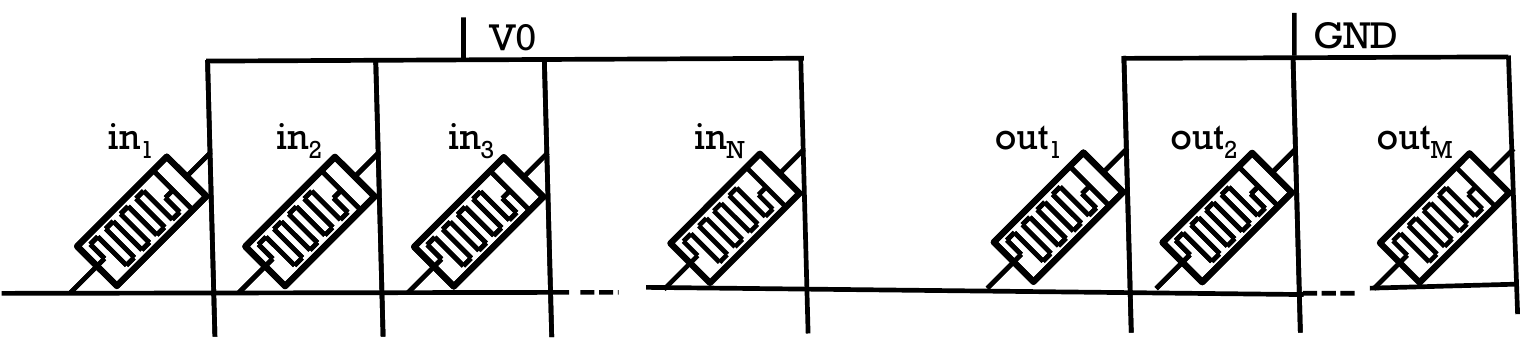}
\caption{ Schematic of the proposed $\mathrm{MinN\_M}$ minority gate.
}
\label{fig:MinN_2}
\end{figure}

\begin{table}[t]

\caption{Truth table showing the input combinations $A_1^*, B_1^*, A_0, B_0,$ and $C_0$, the output $C_2'$, count values (Count and Count$^*$), and the corresponding outputs of the conventional and proposed weighted minority logic function (Min5 and Min5$^*$).}
\centering
\footnotesize
\setlength{\tabcolsep}{3pt}
\resizebox{\columnwidth}{!}{
\begin{tabular}{|ccccc|c|cc|cc|}
\hline
$A_1^*$ & $B_1^*$ & $A_0$ & $B_0$ & $C_0$ & $C_2'$ & Count & Min5 & Count$^*$ & Min5$^*$ \\
\hline
0 & 0 & 0 & 0 & 0 & 1 & 0 & 1 & 0 & 1 \\
0 & 0 & 0 & 0 & 1 & 1 & 1 & 1 & 1 & 1 \\
0 & 0 & 0 & 1 & 0 & 1 & 1 & 1 & 1 & 1 \\
0 & 0 & 0 & 1 & 1 & 1 & 2 & 1 & 2 & 1 \\
0 & 0 & 1 & 0 & 0 & 1 & 1 & 1 & 1 & 1 \\
0 & 0 & 1 & 0 & 1 & 1 & 2 & 1 & 2 & 1 \\
0 & 0 & 1 & 1 & 0 & 1 & \cellcolor{skyblue}2 & 1 & 2 & 1 \\
0 & 0 & 1 & 1 & 1 & 1 & \cellcolor{skyblue}3 & \cellcolor{red}0 & 3 & 1 \\
0 & 2 & 0 & 0 & 0 & 1 & 1 & 1 & 2 & 1 \\
0 & 2 & 0 & 0 & 1 & 1 & 2 & 1 & 3 & 1 \\
0 & 2 & 0 & 1 & 0 & 1 & 2 & 1 & \cellcolor{skyblue}3 & 1 \\
0 & 2 & 0 & 1 & 1 & 0 & 3 & 0 & \cellcolor{skyblue}4 & 0 \\
0 & 2 & 1 & 0 & 0 & 1 & 2 & 1 & 3 & 1 \\
0 & 2 & 1 & 0 & 1 & 0 & 3 & 0 & 4 & 0 \\
0 & 2 & 1 & 1 & 0 & 0 & 3 & 0 & 4 & 0 \\
0 & 2 & 1 & 1 & 1 & 0 & 4 & 0 & 5 & 0 \\
2 & 0 & 0 & 0 & 0 & 1 & 1 & 1 & 2 & 1 \\
2 & 0 & 0 & 0 & 1 & 1 & 2 & 1 & 3 & 1 \\
2 & 0 & 0 & 1 & 0 & 1 & 2 & 1 & 3 & 1 \\
2 & 0 & 0 & 1 & 1 & 0 & 3 & 0 & 4 & 0 \\
2 & 0 & 1 & 0 & 0 & 1 & 2 & 1 & 3 & 1 \\
2 & 0 & 1 & 0 & 1 & 0 & 3 & 0 & 4 & 0 \\
2 & 0 & 1 & 1 & 0 & 0 & 3 & 0 & 4 & 0 \\
2 & 0 & 1 & 1 & 1 & 0 & 4 & 0 & 5 & 0 \\
2 & 2 & 0 & 0 & 0 & 0 & 2 & \cellcolor{red}1 & 4 & 0 \\
2 & 2 & 0 & 0 & 1 & 0 & 3 & 0 & 5 & 0 \\
2 & 2 & 0 & 1 & 0 & 0 & 3 & 0 & 5 & 0 \\
2 & 2 & 0 & 1 & 1 & 0 & 4 & 0 & 6 & 0 \\
2 & 2 & 1 & 0 & 0 & 0 & 3 & 0 & 5 & 0 \\
2 & 2 & 1 & 0 & 1 & 0 & 4 & 0 & 6 & 0 \\
2 & 2 & 1 & 1 & 0 & 0 & 4 & 0 & 6 & 0 \\
2 & 2 & 1 & 1 & 1 & 0 & 5 & 0 & 7 & 0 \\
\hline
\end{tabular}
}
\label{tab:TT_Min5_2}
\end{table}

\begin{figure}[!tb] 
\centering
\includegraphics[width=1\columnwidth]{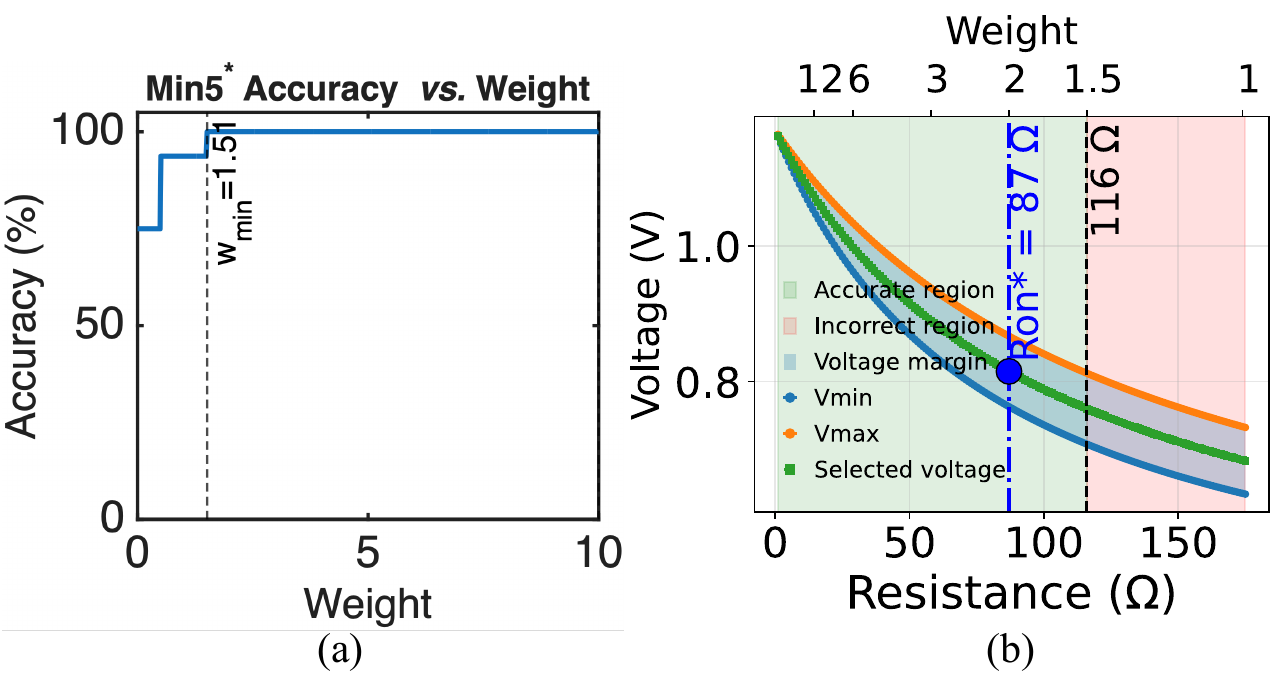}
\caption{Weight selection for $\mathrm{Min5}^{*}$: (a) theoretical accuracy versus weight parameter $W$, showing correct operation for $W>1.51$; (b) LTspice validation of accuracy and operating-voltage margin versus $W$ and corresponding $R_{\mathrm{on}}^{*}$, supporting the selection of $R_{\mathrm{on}}^{*}=87\,\Omega$ ($W=2$).}
\label{fig:Robust}
\end{figure}

The proposed methodology comprises two primitives: (i) $\mathrm{MinN\_M}$, which provides $M$ identical minority outputs along with increasing the operating-voltage margin, and (ii) $\mathrm{Min5\_2}^{*}$, which exploits a weighted LRS state to directly generate $C_2'$.

\subsection{
Proposed $\mathrm{MinN\_M}$ Operation}
The proposed $\mathrm{MinN\_M}$ gate preserves the $N$-input minority function of the~\gls{felix} minority gate while generating $M$ identical outputs within a single computational step. As shown in~\Cref{fig:MinN_2}, $M$ output memristors are connected in parallel, resulting in the same voltage across both memristors. Therefore, both memristors experience the same voltage and attain identical minority logic states, making the computed output simultaneously available. This eliminates the additional copy operation required when multiple outputs are needed. In~\gls{imply} logic, COPY requires an additional memristor and three steps: one initialization and two computation steps~\cite{kim2019family}. FELIX-OR implements COPY as \(A \lor 0\) in two steps (initialization and OR), and requires an additional memristor~\cite{60_cheng2019functional}.
In contrast, $\mathrm{MinN\_M}$ provides all outputs directly, eliminating the additional memristor and computational steps.

To ensure reliable minority evaluation, the applied voltage $V_0$ must lie within the operating window defined by $V_{\min}$ and $V_{\max}$. For an $N$-input minority operation, these limits are given by

\begin{equation}
\begin{aligned}
R_{\mathrm{eq,min}}^{X}
&=\frac{R_{on}}{\lfloor N/2\rfloor+1}
 \parallel
 \frac{R_{off}}{N-\lfloor N/2\rfloor-1},\\
R_{\mathrm{eq,max}}^{X}
&=\frac{R_{on}}{\lfloor N/2\rfloor}
 \parallel
 \frac{R_{off}}{N-\lfloor N/2\rfloor},\\
V_{\min/\max}
&=|v_{on}|
\frac{(R_{on}\parallel R_{on})+R_{\mathrm{eq,min/max}}^{X}}
     {R_{on}\parallel R_{on}} .
\end{aligned}
\label{eq:vminmax}
\end{equation}

Here, $\lfloor \cdot \rfloor$ denotes the floor operator, which returns the largest integer less than or equal to its argument.

For the proposed $\mathrm{MinN\_M}$ architecture, the $M$ parallel output memristors yield $R_{\mathrm{on}}/M$, compared with $R_{\mathrm{on}}$ for the single-output FELIX minority gate. Defining the operating-voltage margin as \(\Delta V = V_{\max} - V_{\min}\), the proposed architecture yields

\begin{equation}
\begin{aligned}
\Delta V_{\mathrm{MinN\_M}}^{\mathrm{Proposed}}
&=
\left(
R_{\mathrm{eq,max}}^{X}
-
R_{\mathrm{eq,min}}^{X}
\right)
\frac{|v_{\mathrm{on}}|}
{R_{\mathrm{out}}} \\
&=
M
\left(
R_{\mathrm{eq,max}}^{X}
-
R_{\mathrm{eq,min}}^{X}
\right)
\frac{|v_{\mathrm{on}}|}
{R_{\mathrm{on}}}
=
M\Delta V_{\mathrm{MinN\_1}}^{\mathrm{FELIX}} 
\end{aligned}
\label{eq:deltaV}
\end{equation}
Therefore, \(\Delta V_{\mathrm{MinN\_M}}^{\mathrm{Proposed}} = M\Delta V_{\mathrm{MinN\_1}}^{\mathrm{FELIX}}\), establishing that the operating-voltage margin increases linearly with the number of parallel output memristors. A wider operating-voltage margin improves tolerance to memristor variations and enhances logic fidelity \cite{park2026step}.
For non-destructive input, the applied voltage must remain below $v_{\mathrm{off}}$, which denotes the minimum voltage required to switch an input memristor to the LRS~\cite{kvatinsky2014magic,NIMP_OR}. Therefore, the operating-voltage range is given by

\begin{equation}
V_{\min} < V_0 < \min(V_{\max},v_{\mathrm{off}})
\label{eq:NonDestruct}
\end{equation}
which ensures both correct switching of the output memristors and non-destructive operation of the input memristors.

\subsection{Proposed Weighted $\mathrm{Min5\_2}^*$ Operation}\label{sec:design2}
The proposed $\mathrm{Min5\_2}^{*}$ gate combines the dual-output $\mathrm{MinN\_2}$ architecture with weighted minority logic to directly generate the complemented carry, $C_2'$ of the proposed 2-bit adder in a single computational step. 
~\Cref{tab:TT_Min5_2} compares the conventional 5-input minority function with the required $C_2'$, using inputs $(A_1,B_1,A_0,B_0,C_0)$. The conventional minority operation is determined by $\mathrm{Count}=A_1+B_1+A_0+B_0+C_0$ with a  decision threshold of $5/2=2.5$.
It's output is logic `1' when $\mathrm{Count}<2.5$ and logic `0' when $\mathrm{Count}>2.5$. As shown in~\Cref{tab:TT_Min5_2}, the conventional $\mathrm{Min5}$ function differs from the $C_2'$ for only two input combinations, $`00111'$ and $`11000'$. 
To resolve these mismatches, we introduce a weighting factor $W$ for the MSB inputs $A_1$, and $B_1$, while retaining unit weights for the LSB inputs and carry-in. The weighted inputs are represented as $A_1^*=W*A_1$ and $B_1^*=W*B_1$. The corresponding weighted count is $\mathrm{Count}^*=W*A_1+W*B_1+A_0+B_0+C_0$. The maximum weighted count is $\mathrm{Count}_{\max}^{*}=2W+3$, and the minority output is logic 1 below half this value and logic 0 above it.
A MATLAB script-based truth-table analysis sweeps ($W$) from $0$ to $10$ in increments of 0.1. As shown in~\Cref{fig:Robust} (a), $C_2'$ is correctly realized with $\mathrm{Min5}^{*}$ function for $W>1.51$. This result establishes the theoretical weighting condition. 
For $W=2$, the decision threshold is $\mathrm{Count}_{\max}^*/2=7/2=3.5$, yielding logic ‘1’ for $\mathrm{Count}^*<3.5$ and logic ‘0’ for $\mathrm{Count}^*>3.5$.
 
The key design innovation is the physical realization of this weighting through two LRSs. The MSB inputs use a weighted LRS, whereas the LSB inputs and carry-in use the conventional LRS. Both LRS levels ($R_{\mathrm{on}}, R_{\mathrm{on}}^{*}$) represent logic 1, while the HRS ($R_{\mathrm{off}}$), represents logic 0. The three resistance states corresponding to weights ({0,1,2}) are
$\{R_{\mathrm{off}},R_{\mathrm{on}},R_{\mathrm{on}}^{*}\}=\{1933.15, 174, 87\}\,\Omega$,
Because the weighting is determined by conductance, the resistance values satisfy $R_{\mathrm{on}}/R_{\mathrm{on}}^{*}=174/87=2$. Thus, the additional LRS enables the MSB inputs to contribute twice the conductance of the unit-weight inputs without changing the binary logic-state mapping. The use of two LRS levels is supported by prior studies demonstrating multilevel resistance states in memristive devices \cite{zahoor2020resistive,perez2021multilevel,CHAI2025168181,Liu_2025,zulfiqar2026energy,wang2026characteristics,prajapati2026validating}.
The operating-voltage range is determined by the two weighted-count values adjacent to the decision threshold, $\mathrm{Count}^{*}=3$ and $\mathrm{Count}^{*}=4$. Since input combinations with the same weighted count can yield different parallel equivalent resistances, the maximum equivalent resistance at $\mathrm{Count}^{*}= 4$ determines ($V_{\min}$), while the minimum equivalent resistance at $\mathrm{Count}^{*}= 3$ determines $V_{\max}$. Accordingly, the operating voltage must satisfy the limits derived in~\Cref{eq:Min5*Vmin} and~\Cref{eq:Min5*Vmax} , while also meeting the non-destructive input constraint in~\Cref{eq:NonDestruct}.
\begin{equation}
V_{\min} =
\frac{
(R_{\text{on}}^* \parallel R_{\text{on}}^*)
+
(R_{\text{off}} \parallel R_{\text{on}}^* \parallel R_{\text{off}} \parallel R_{\text{on}} \parallel R_{\text{on}})
}{
R_{\text{on}}^* \parallel R_{\text{on}}^*
}
\, |v_{\text{on}}|
\label{eq:Min5*Vmin}
\end{equation}

\begin{equation}
V_{\max} =\frac{
(R_{\text{on}}^* \parallel R_{\text{on}}^*)
+
(R_{\text{off}} \parallel R_{\text{on}}^* \parallel R_{\text{off}} \parallel R_{\text{on}} \parallel R_{\text{off}})
}{
R_{\text{on}}^* \parallel R_{\text{on}}^*
}
\, |v_{\text{on}}|
\label{eq:Min5*Vmax}
\end{equation}
To validate the theoretical weight selection at the circuit level, LTspice simulations were performed for different values of the weighted resistance ($R_{\mathrm{on}}^{*}= 10, 50, 100, 115, 116, 117, 174\,\Omega$). As shown in \Cref{fig:Robust}(b), the lower x-axis represents $R_{\mathrm{on}}^{*}$, while the upper x-axis indicates the corresponding weight $W$. The light-blue shaded region between ($V_{\min}$) and ($V_{\max}$) represents the operating-voltage range, with the selected operating voltage set to the midpoint of these limits. The light-green and light-red regions indicate correct and incorrect operation, respectively. At $R_{\mathrm{on}}^{*}=117\,\Omega$, corresponding to $W=1.5$, the primitive fails for input combination $00111$, whereas it operates correctly at $116\,\Omega$. 
Although smaller values of $R_{\mathrm{on}}^{*}$ can maintain correct operation but with reduced the operating-voltage margin. The simulations show that the primitive remains functional at $R_{\mathrm{on}}^{*}=10\,\Omega$, but with a very narrower margin. Therefore, $R_{\mathrm{on}}^{*}=87\,\Omega$, corresponding to (W=2), is selected as a optimal design point that satisfies the Boolean-function requirement while retaining a suitable operating-voltage margin.

\begin{figure*}[t] 
\centering
\includegraphics[width=2.1\columnwidth]{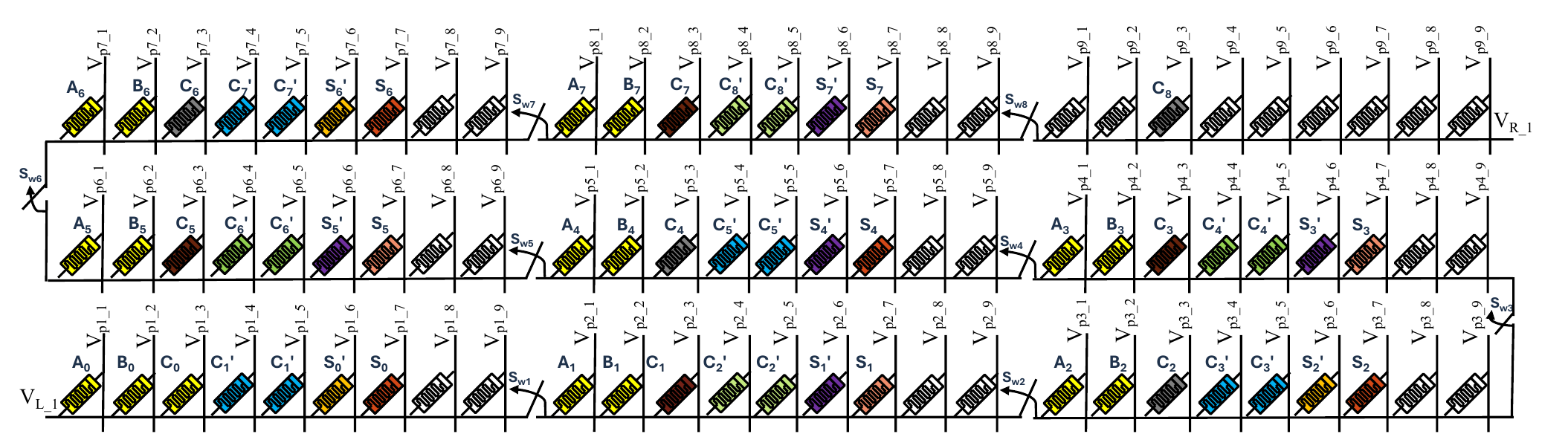}
\caption{Crossbar (1T--1R) implementation of the proposed 8-bit adders with partition switches $\mathrm{S}_{W1}$--$\mathrm{S}_{W8}$. Access transistors are omitted for clarity. Colored memristors indicate computational devices and follow the color scheme used in the corresponding block diagrams, while yellow memristors represent input devices. The sum outputs ($S_0$, $S_2$, $S_4$) and ($S_6$) are highlighted in orange, while ($S_1$, $S_3$, $S_5$,) and ($S_7$) are highlighted in light orange. The final carry output, ($C_8$), is highlighted in gray.
}

\label{fig:AdderCrossbar}
\end{figure*}

\begin{figure*}[t] 
\centering
\includegraphics[width=2.1\columnwidth]{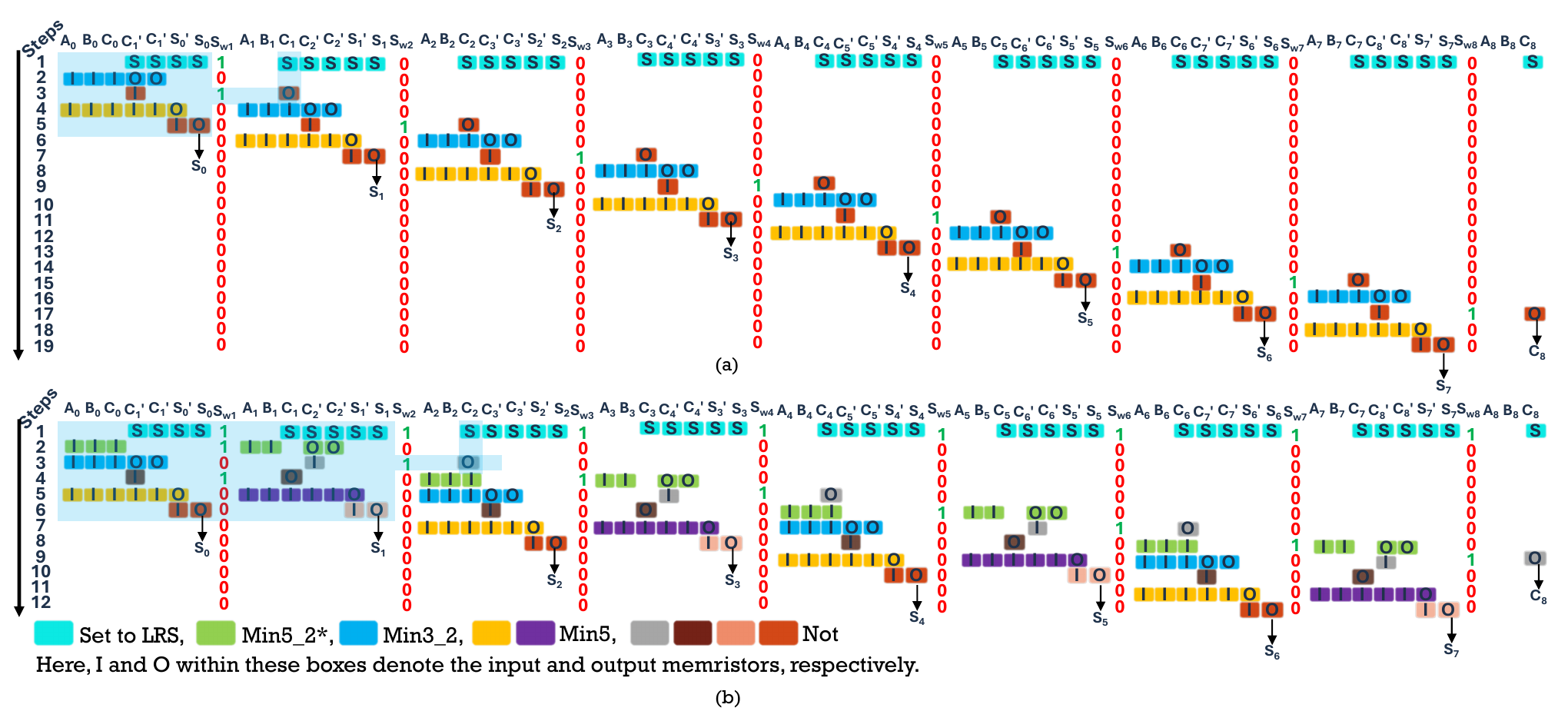}
\caption{Flowcharts illustrating the  sequences of the 8-bit proposed adder algorithms: (a) Proposed Adder~1 and (b) Proposed Adder~2. The operations corresponding to the respective 1-bit and 2-bit adder units are highlighted in blue. Arrows indicate the steps at which the sum outputs $S_0$--$S_7$ and the final carry output $C_8$ become available.}
\label{fig:flowcharts}
\end{figure*}

\begin{figure}[t] 
\centering
\includegraphics[width=0.65\columnwidth]{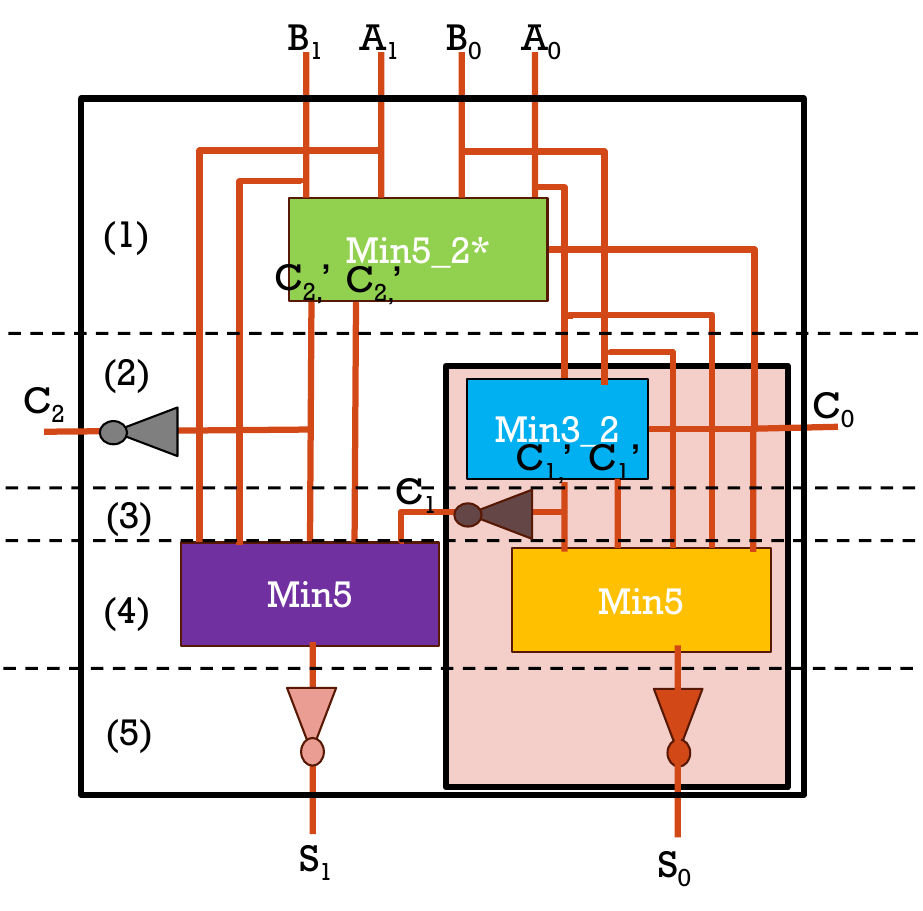}
\caption{Block diagram of the proposed adders. The complete block implements a 2-bit adder with inputs $A_1$, $B_1$, $A_0$, $B_0$, and $C_0$, and outputs $S_0$, $S_1$, and $C_2$. The proposed 1-bit adder is highlighted in pink and generates $S_0$ and $C_1$ from inputs $A_0$, $B_0$, and $C_0$. Black dashed lines indicate the sequential computational steps, labeled (1)--(5).}
\label{fig:Block2-bit adder}
\end{figure}

\begin{figure}[!tb] 
\centering
\includegraphics[width=0.98\columnwidth]{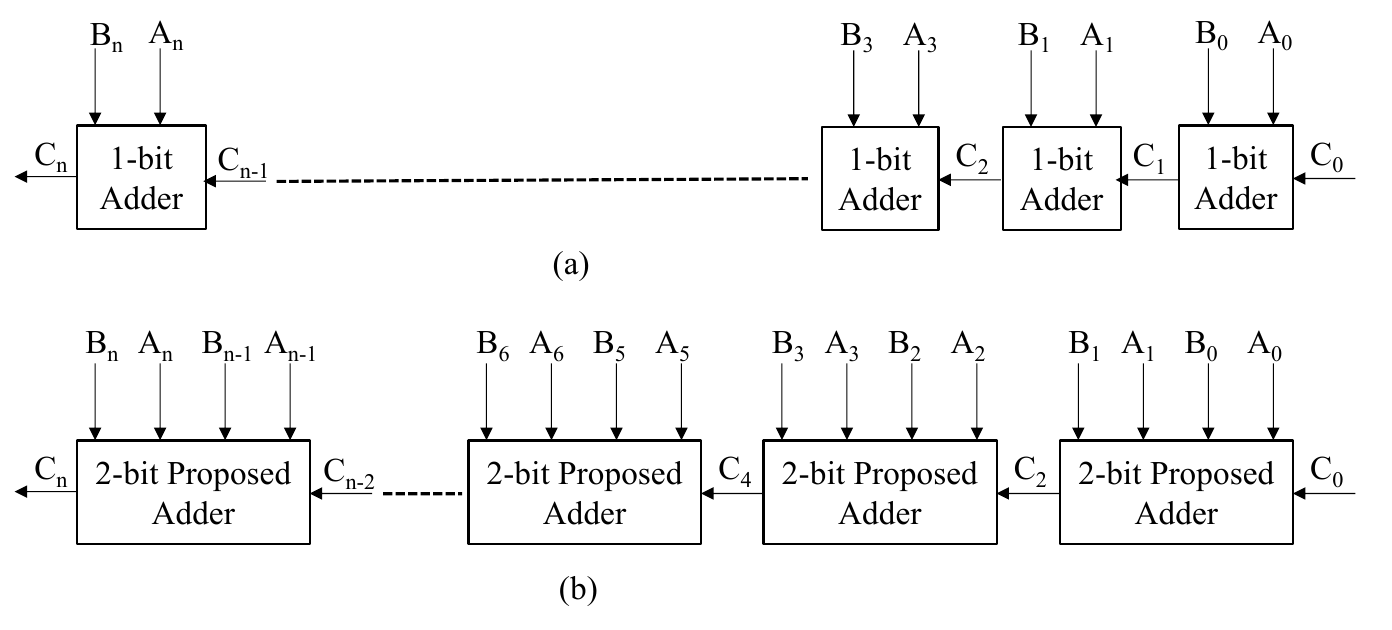}
\caption{Ripple-carry adder architectures: (a) based on the 1-bit adder (Proposed Adder 1) and (b) based on the 2-bit adder block (Proposed Adder 2).}
\label{fig:RCA}
\end{figure}
\begin{table}[t]
\centering
\caption{Proposed Adder1: Algorithmic implementation of the proposed MIN–NOT 8-bit ripple-carry adder. The corresponding 1-bit adder unit is highlighted in blue.}
\scriptsize
\begin{tabular}{@{}c@{}p{4.3cm}@{}p{4.2cm}@{}}
\hline
Step & Sum Operation & Carry Operation \\
\hline
1 & Initialize $S_i'$ and $S_i$ to LRS (SET)
& Initialize $C_i'$ and $C_i$ to LRS (SET)\\

2  &  & \cellcolor{skyblue}$C_{1}',\,C_{1}'=\text{Min3\_2}(C_0,B_0,A_0)$ \\

3  &  & \cellcolor{skyblue}$C_1=\text{Not}(C_{1}')$ \\

4  & \cellcolor{skyblue}$S_0'=\text{Min5}(C_{1}',C_{1}',C_0,B_0,A_0)$ 
   & $C_{2}',C_{2}'=\text{Min3\_2}(A_1,B_1,C_1)$ \\

5  & \cellcolor{skyblue}$S_0=\text{Not}(S_0')$
   & $C_2=\text{Not}(C_{2}')$ \\

6  & $S_1'=\text{Min5}(C_{2}',C_{2}',C_1,B_1,A_1)$
   & $C_{3}',C_{3}'=\text{Min3\_2}(C_2,B_2,A_2)$ \\

7 & $S_1=\text{Not}(S_1')$
   & $C_3=\text{Not}(C_{3}')$ \\

8  & $S_2'=\text{Min5}(C_{3}',C_{3}',C_2,B_2,A_2)$
   & $C_{4}',C_{4}'=\text{Min3\_2}(C_3,B_3,A_3)$ \\

9 & $S_2=\text{Not}(S_2')$
   & $C_4=\text{Not}(C_{4}')$ \\

10  & $S_3'=\text{Min5}(C_{4}',C_{4}',C_3,B_3,A_3)$
   & $C_{5}',C_{5}'=\text{Min3\_2}(C_4,B_4,A_4)$ \\

11 & $S_3=\text{Not}(S_3')$
   & $C_5=\text{Not}(C_{5}')$ \\

12 & $S_4'=\text{Min5}(C_{5}',C_{5}',C_4,B_4,A_4)$
   & $C_{6}',C_{6}'=\text{Min3\_2}(C_5,B_5,A_5)$ \\

13 & $S_4=\text{Not}(S_4')$
   & $C_6=\text{Not}(C_{6}')$ \\

14 & $S_5'=\text{Min5}(C_{6}',C_{6}',C_5,B_5,A_5)$
   & $C_{7}',C_{7}'=\text{Min3\_2}(C_6,B_6,A_6)$ \\

15 & $S_5=\text{Not}(S_5')$
   & $C_7=\text{Not}(C_{7}')$ \\

16 & $S_6'=\text{Min5}(C_{7}',C_{7}',C_6,B_6,A_6)$
   & $C_{8}',C_{8}'=\text{Min3\_2}(C_7,B_7,A_7)$ \\

17 & $S_6=\text{Not}(S_6')$
   & $C_8=\text{Not}(C_{8}')$ \\

18 & $S_7'=\text{Min5}(C_{8}',C_{8}',C_7,B_7,A_7)$ & \\

19 & $S_7=\text{Not}(S_7')$ & \\

\hline
\end{tabular}
\label{tab:adder_algo1}
\end{table}

\begin{table*}[t]
\centering
\caption{Proposed Adder 2: Algorithmic implementation of the proposed Min, Min$^{*}$-NOT 8-bit ripple-carry adder. The corresponding 2-bit adder unit is highlighted in blue. }
\scriptsize
\renewcommand{\arraystretch}{1.1}
\begin{tabular}{c l l l l}
\hline
\textbf{Step} & \textbf{} & \textbf{} & \textbf{} & \textbf{} \\
\hline
1 & Initialize $S_i'$ and $S_i$ to LRS (SET)& &
& Initialize $C_i'$ and $C_i$ to LRS (SET)\\
2  &  &  &  & 
\cellcolor{skyblue}$C_{2}',C_{2}'=\text{Min5\_2}^{*}
(C_0,B_1,B_0,A_1,A_0)$ \\

3  &  &  & 
\cellcolor{skyblue}$C_2=\text{Not}(C_{2}')$ 
& \cellcolor{skyblue}$C_{1}',C_{1}'=\text{Min3\_2}
(C_0,B_0,A_0)$ \\

4  &  &  & 
\cellcolor{skyblue}$C_1=\text{Not}(C_{1}')$ 
& $C_{4}',C_{4}'=\text{Min5\_2}^{*}
(C_2,B_3,B_2,A_3,A_2)$ \\

5 & \cellcolor{skyblue}$S_0'=\text{Min5}
(C_{1}',C_{1}',C_0,B_0,A_0)$ 
& \cellcolor{skyblue}$S_1'=\text{Min5}
(C_{2}',C_{2}',C_1,B_1,A_1)$ 
& $C_4=\text{Not}(C_{4}')$ 
& $C_{3}',C_{3}'=\text{Min3\_2}
(C_2,B_2,A_2)$ \\

6  & \cellcolor{skyblue}$S_0=\text{Not}(S_0')$ 
& \cellcolor{skyblue}$S_1=\text{Not}(S_1')$ 
& $C_3=\text{Not}(C_{3}')$ 
& $C_{6}',C_{6}'=\text{Min5\_2}^{*}
(C_4,B_5,B_4,A_5,A_4)$ \\

7  & $S_2'=\text{Min5}
(C_{3}',C_{3}',C_2,B_2,A_2)$ 
& $S_3'=\text{Min5}
(C_{4}',C_{4}',C_3,B_3,A_3)$ 
& $C_6=\text{Not}(C_{6}')$ 
& $C_{5}',C_{5}'=\text{Min3\_2}
(C_4,B_4,A_4)$ \\

8 & $S_2=\text{Not}(S_2')$ 
& $S_3=\text{Not}(S_3')$ 
& $C_5=\text{Not}(C_{5}')$ 
& $C_{8}',C_{8}'=\text{Min5\_2}^{*}
(C_6,B_7,B_6,A_7,A_6)$ \\

9  & $S_4'=\text{Min5}
(C_{5}',C_{5}',C_4,B_4,A_4)$ 
& $S_5'=\text{Min5}
(C_{6}',C_{6}',C_5,B_5,A_5)$ 
& $C_8=\text{Not}(C_{8}')$ 
& $C_{7}',C_{7}'=\text{Min3\_2}
(C_6,B_6,A_6)$ \\

10  & $S_4=\text{Not}(S_4')$ 
& $S_5=\text{Not}(S_5')$ 
& $C_7=\text{Not}(C_{7}')$ 
& \\

11 & $S_6'=\text{Min5}
(C_{7}',C_{7}',C_6,B_6,A_6)$ 
& $S_7'=\text{Min5}
(C_{8}',C_{8}',C_7,B_7,A_7)$ 
&  & \\

12 & $S_6=\text{Not}(S_6')$ 
& $S_7=\text{Not}(S_7')$ 
&  & \\
\hline
\end{tabular}

\label{tab:adder_algo2}
\end{table*}

\section{Proposed Adders}
\label{sec:proposed_adder}

The proposed adder architectures minimize computational latency by combining crossbar-level parallelism with logic-level optimization. The crossbar is partitioned into independently operable regions, allowing operations at different bit positions to overlap according to their data dependencies. The key principle is to generate carry signals early so that subsequent bit positions can begin processing before the preceding sum computations are completed.
Proposed Adder~1 applies this principle using a $MinN\_M$ for 1-bit adder unit, whereas Proposed Adder~2 employs a $\mathrm{Min5\_2}^{*}$, $MinN\_M$ to generate the complemented carry of a 2-bit block in a single computational step. The architectures and their 8-bit computational schedules are illustrated in~\Cref{fig:Block2-bit adder,fig:RCA,fig:AdderCrossbar,fig:flowcharts} and detailed in~\Cref{tab:adder_algo1,tab:adder_algo2}. Both designs can be extended to $N$ bits.

\subsection{Proposed Adder 1}

Proposed Adder~1 employs the dual-output minority primitive $\mathrm{Min3\_2}$, the 5-input minority primitive $\mathrm{Min5}$~\cite{gupta2018felix}, and NOT~\cite{kvatinsky2014magic} operations. The $\mathrm{Min3\_2}$ primitive generates two identical complemented carry outputs in a single operation, eliminating additional copy operations. One $C_1'$ output is used for carry generation and reused in subsequent steps, while the two identical outputs  required by the sum-computation. Before computation, the intermediate and output memristors are initialized to the LRS in a single step. The 1-bit unit therefore requires five steps, including initialization, with the carry and sum outputs becoming available at Steps~3 and~5, respectively.

For the $N$-bit implementation, each bit position is assigned to a separate crossbar partition, requiring $N$ bit-level partitions. As shown in~\Cref{fig:flowcharts}(a), the first bit generates its complemented carry using $\mathrm{Min3\_2}$, followed by a NOT operation to obtain the carry output. Once available, this carry enables the next partition to begin carry computation while the preceding partition completes its sum using $\mathrm{Min5}$ and a NOT operation. Although the four logic-operation steps within each 1-bit unit follow their required sequential dependencies, operations across adjacent partitions overlap. This staggered execution reduces the overall latency without requiring the complete computation of each bit to finish before processing the next bit begins.
The resulting $N$-bit implementation requires $2N+3$ steps and $7N+1$ memristors.

\subsection{Proposed Adder 2}

Proposed Adder~2 extends the same scheduling principle using the proposed weighted dual-output minority primitive $\mathrm{Min5\_2}^{*}$, together with $\mathrm{Min3\_2}$, $\mathrm{Min5}$~\cite{gupta2018felix}, and NOT~\cite{kvatinsky2014magic} operations. The $\mathrm{Min5\_2}^{*}$ primitive directly generates two identical complemented carry outputs for a 2-bit block in one operation, enabling carry computation to advance two bit positions at a time.
Before computation, the intermediate and output memristors are initialized to their required LRS values. The LSB uses $R_{\mathrm{on}}=174\,\Omega$, whereas the weighted MSB uses $R_{\mathrm{on}}^{*}=87\,\Omega$, corresponding to a weight of $2$. Both resistance levels represent logic~1 but require the logic primitives to accommodate different input and output resistance configurations.
Accordingly, the four NOT configurations shown by different colors in~\Cref{fig:flowcharts}(b) are $\mathrm{NOT}(R_{\mathrm{on}},R_{\mathrm{on}})$, $\mathrm{NOT}(R_{\mathrm{on}},R_{\mathrm{on}}^{*})$, $\mathrm{NOT}(R_{\mathrm{on}}^{*},R_{\mathrm{on}})$, and $\mathrm{NOT}(R_{\mathrm{on}}^{*},R_{\mathrm{on}}^{*})$. These configurations implement the same Boolean NOT function but accommodate the different LRS values. Specifically, the 1-bit and 2-bit carry transfers use $\mathrm{NOT}(R_{\mathrm{on}},R_{\mathrm{on}}^{*})$ and $\mathrm{NOT}(R_{\mathrm{on}}^{*},R_{\mathrm{on}})$, respectively. The two colors used for $\mathrm{Min5}$ similarly distinguish the LSB and weighted-MSB resistance configurations. Their operating-voltage ranges and selected voltages are reported in the circuit-level simulation section.

For the $N$-bit implementation, the $N$ bit-level partitions are grouped into adjacent 2-bit computational blocks. As illustrated in~\Cref{fig:flowcharts}(b), the first block generates its complemented carry using $\mathrm{Min5\_2}^{*}$, after which a NOT operation produces the carry in the required resistance state. The next block can then initiate carry computation while the preceding block completes its sum outputs. Within each block, $\mathrm{Min3\_2}$ generates the complemented carry associated with the LSB, while $\mathrm{Min5}$ and NOT operations produce the sums. This schedule overlaps carry computation across successive blocks with the remaining operations of preceding blocks, reducing latency relative to Proposed Adder~1.
For even \(N\), the implementation requires \(N+4\) steps and \(7N+1\) memristors. For odd \(N\), the remaining bit is processed using the 1-bit unit of Proposed Adder~1.

\section{Circuit Level Simulations}\label{sec:cl_sim}
\subsection{Simulation Setup}
The proposed adder designs were validated through circuit-level simulations using LTSpice. The behavior of the memristive devices was modeled using the only realistic behavioral model MemSim+, which was fitted to the experimentally measured characteristics of inkjet-printed~\gls{ecm}-based memristors fabricated at the Karlsruhe Institute of Technology (KIT). The memristor structure consists of Ag as the top electrode, Au as the bottom electrode, and ZnO as the active switching layer. 
The key fitting parameters of MemSim+ model are summarized in~\Cref{tab:ecm_params_full}~\cite{MemSim+}.
Memristive computing is an emerging technology, and device modeling remains an active area of development. Although MemSim+ captures the behavior of the selected printed ECM memristors, its existing formulation does not explicitly represent multiple distinguishable LRSs. However, experimental studies~\cite{zahoor2020resistive, perez2021multilevel, CHAI2025168181, Liu_2025, zulfiqar2026energy, wang2026characteristics, prajapati2026validating} have demonstrated the feasibility of realizing multiple LRSs in memristive devices, as discussed in~\Cref{sec:intro} and~\Cref{sec:design_methodology}. To evaluate the proposed weighted minority primitive, the model was therefore adapted by incorporating the additional LRS, ($R_{\mathrm{on}}^{*}$), as a manually specified resistance state. This approach enables circuit-level evaluation of the proposed logic under the required resistance conditions, but does not imply that the selected ($R_{\mathrm{on}}^{*}$) value has been experimentally characterized for the specific device technology. Developing a memristor model that explicitly captures multiple LRSs and their switching characteristics is left as future work for researchers in memristor device modeling.
The logic primitives used in the proposed adders, together with their output functions, operating-voltage ranges, and the selected operating voltages, are listed in~\Cref{tab:Operands}. The four NOT configurations account for the different input and output LRS values required by the Proposed  Adder~2. The operating voltages were selected using a Python-based static analysis script that evaluated each primitive over the considered variation space, comprising resistance-state variations of 0–30\% and threshold-voltage variations of 0–6\%. For each primitive, the operating voltage was swept across its available operating range in 0.01-V increments, and the success rate was evaluated under the considered variations. For primitives with relatively narrow operating-voltage ranges, a voltage near the midpoint generally provided the highest logic fidelity in the static analysis. For NOT configurations with substantially wider operating-voltage ranges, the selected voltage was determined from the sweep to maximize the success rate. Thus, the selected voltages reflect the simulated robustness of each primitive under the specified variation conditions.
Note that memristors are technology-dependent devices and, therefore, the required operating voltages and parameter values may vary depending on the specific memristive technology used.
For all simulations, the applied input pulses have a pulse width of 30 µs, while the rise and fall times are automatically determined by LTSpice according to the simulator’s default settings. 
The memristor state is interpreted using a normalized state variable, where a value greater than 0.5 corresponds to logic ‘1’, and a value less than or equal to 0.5 corresponds to logic ‘0’.
The energy consumption of the circuit is evaluated using the built-in .meas measurement function in LTSpice. The total energy is calculated as the time integral of the instantaneous power drawn from the supply sources, obtained by multiplying the supply voltages with their corresponding currents over the simulation interval.

\begin{table}[!t]
\centering
\caption{Key parameters of the MemSim+ model fitted to the inkjet-printed ECM memristor~\cite{MemSim+}.}
\label{tab:ecm_params_full}
\scriptsize
\setlength{\tabcolsep}{4pt}
\renewcommand{\arraystretch}{1.1}

\resizebox{\columnwidth}{!}{
\begin{tabular}{lccccccc}
\hline
\textbf{Parameter} &
$R_{\mathrm{off}}$ &
$R_{\mathrm{on}}$ &
$R_{\mathrm{on}}^{*}$ &
$v_{\mathrm{off}}$ &
$v_{\mathrm{on}}$ &
$k_{\mathrm{off}}$ &
$k_{\mathrm{on}}$ \\
\hline

Value &
1933.15 &
174 &
87 &
1.56 &
-0.39 &
406.48 &
-62.37 \\
\hline
\end{tabular}
}

\footnotesize{The value of $R_{\mathrm{on}}^{*}$ is manually adjusted to exhibit twice the value of $R_{\mathrm{on}}$ and does not correspond to experimentally measured data.}
\end{table}

\begin{table}[!t]
\caption{Operating-voltage ranges and selected operating voltages of the logic primitives employed in the proposed adders for ECM technology.}
\centering
\footnotesize
\resizebox{\columnwidth}{!}{
\begin{tabular}{lcccc}
\hline
Primitives & Output & Range (V) & Margin&  Sel(V)\\
\hline
$\mathrm{Min3\_2}(R_{\mathrm{on}}, R_{\mathrm{on}})$ & $C_1'$ & 0.763--1.051 & 0.287& 0.91 \\
$\mathrm{Min5}(R_{\mathrm{on}}, R_{\mathrm{on}})$ & $S_0'$ & 0.512--0.562 & 0.049& 0.54 \\
$\mathrm{Not}(R_{\mathrm{on}}, R_{\mathrm{on}})$ & $S_0$, $C_1$ &0.78--4.723 & 3.94 & 1.00\\
$\mathrm{Min5\_2}^{*}((R_{\mathrm{on}},R_{\mathrm{on}}^{*}), R_{\mathrm{on}}^{*})$ 
& $C_2'$ & 0.763--0.867& 0.103 & 0.82\\
$\mathrm{Min5}(R_{\mathrm{on}}^{*}, R_{\mathrm{on}}^{*})$ & $S_2'$ &0.516--0.572  & 0.056 & 0.54  \\
$\mathrm{Not}(R_{\mathrm{on}}, R_{\mathrm{on}}^{*})$ & $C_1$ & 1.170--9.056 & 7.885 & 1.8 \\
$\mathrm{Not}(R_{\mathrm{on}}^{*},R_{\mathrm{on}})$ & $C_2$ & 0.585--4.137 &4.135 &  1.00  \\
$\mathrm{Not}(R_{\mathrm{on}}^{*}, R_{\mathrm{on}}^{*})$ & $S_1$ & 0.780--9.056 &8.275 & 1.00\\
\hline
\end{tabular}
}
\noindent\footnotesize
\textit{Note:} In $\mathrm{Not}(I,O)$, $\mathrm{Min}(I,O)$, and $\mathrm{Min}^{*}((I,I),O)$, $I$ and $O$ denote the input and output resistances of the memristor, respectively, in the LRS.
\normalsize
\label{tab:Operands}
\end{table}

\subsection{Simulation Results of the Proposed Adders}\label{sec:fixed_cl_sim}

\begin{figure}[!tb] 
\centering
\includegraphics[width=0.9\columnwidth]{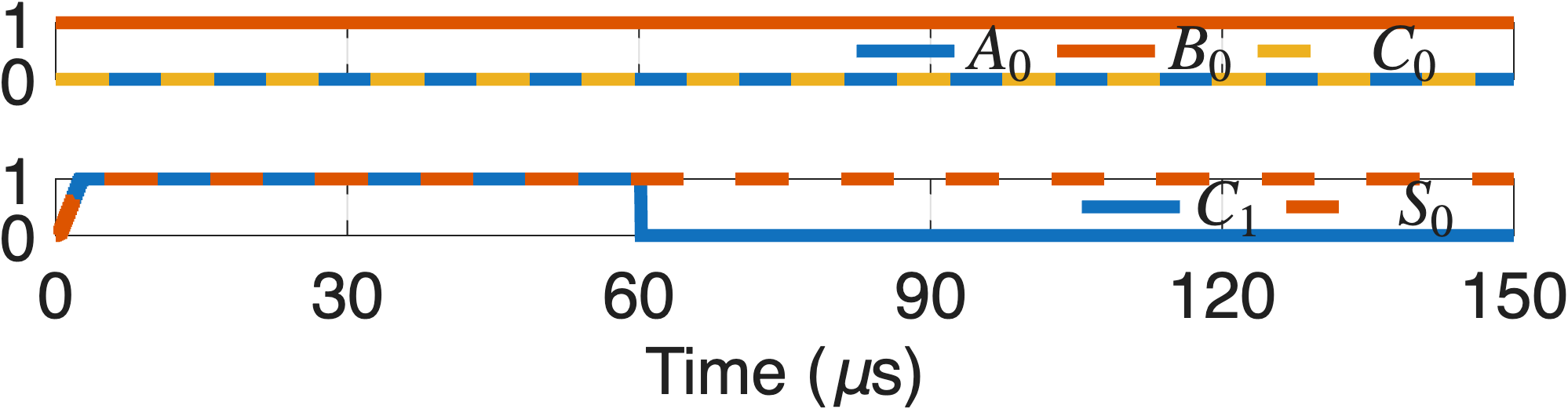}
\caption{Simulation results of the Proposed Adder~1 for a 1-bit addition with inputs $A_0B_0C_0 = 010$, resulting in outputs $C_1S_0 = 01$.}
\label{fig:Adder1-bit}
\end{figure}

\begin{figure}[!tb] 
\centering
\includegraphics[width=0.9\columnwidth]{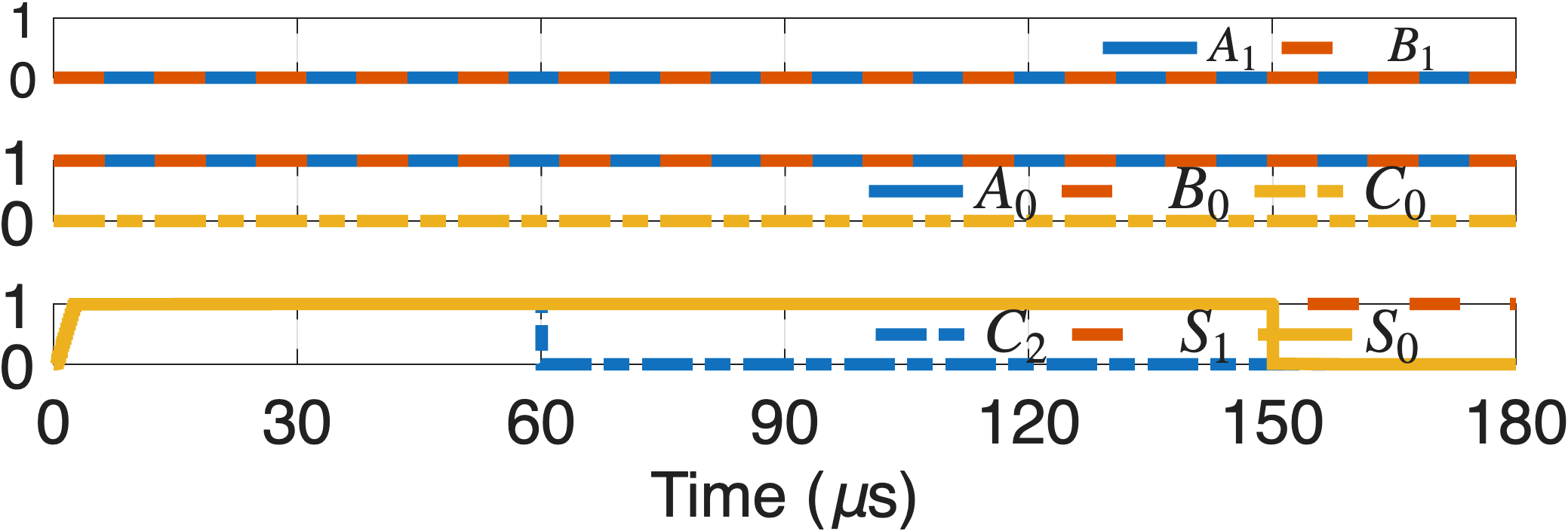}
\caption{Simulation results of the Proposed Adder~2 for a 2-bit addition with inputs $A_1B_1A_0B_0C_0 = 00110$, resulting in outputs $C_2S_1S_0 = 010$.}
\label{fig:Adder2-bit}
\end{figure}

This section presents the simulation results based on MemSim+ nominal model.
It can be observed from the simulation waveforms as shown in~\Cref{fig:Adder1-bit} and~\Cref{fig:Adder2-bit} that both the input and output states remain non-destructive, indicating that the memristive states are preserved during the entire operations.

\subsubsection{Proposed Adder 1}
\begin{figure}[!tb] 
\centering
\includegraphics[width=1\columnwidth]{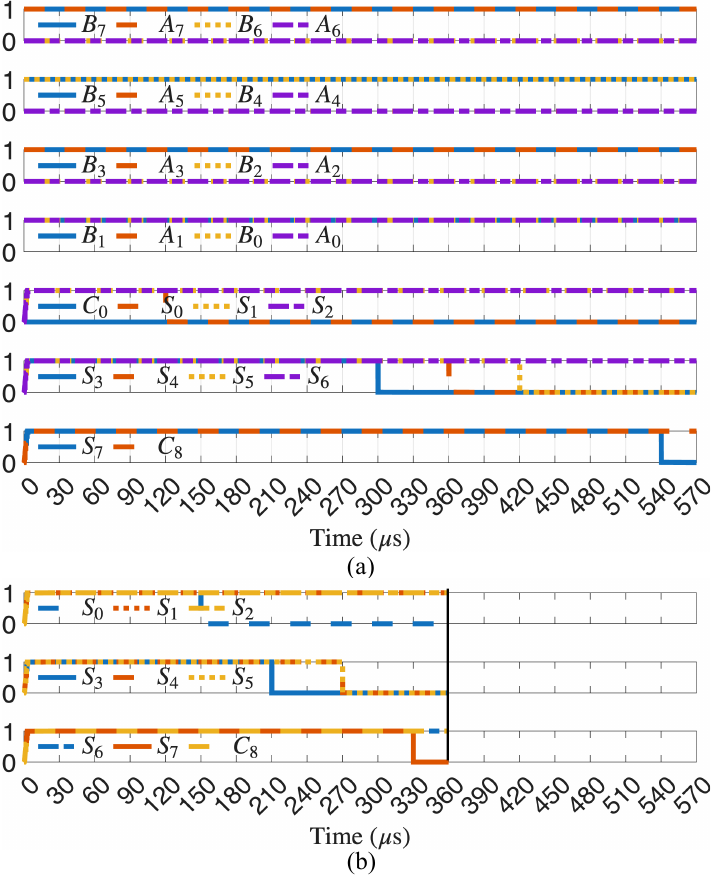}
\caption{Simulation results for an 8-bit addition with inputs $A_7\ldots A_0 = 10001011$ and $B_7\ldots B_0 = 10111011$, resulting in outputs $S_7\ldots S_0 = 01000110$ and $C_8 = 1$: (a) Proposed Adder~1 with a delay of 570~$\mu$s, and (b) Proposed Adder~2 with a delay of 360~$\mu$s. The black line indicates the end of computation.}
\label{fig:Adder8-bit1}
\end{figure}

The simulation results for the proposed 1-bit adder are obtained through one initialization step followed by four computational steps as shown in~\Cref{fig:Adder1-bit}. During the initialization interval from 0 to 30~$\mu$s, the intermediate and output memristors ($S_0$ and $C_1$,) are set to the~\gls{lrs} states. The carry-out ($C_1$) is generated in Step~3, corresponding to the time interval 60--90~$\mu$s, while the sum output ($S_0$) is generated in Step~5, corresponding to 120--150~$\mu$s.
The waveform corresponds to the input combination $A_0=0$, $B_0=1$, and $C_0=0$. The simulation results validate the correct functionality of the proposed adder, producing $S_0=1$ and $C_1=0$, which agrees with the expected logical output. 
Based on the proposed 1-bit adder structure, an 8-bit ripple carry adder is implemented, and the corresponding simulation waveform is shown in~\Cref{fig:Adder8-bit1} (a). The applied inputs are $A_7A_6 \ldots A_0 = 10001011$ and $B_7B_6 \ldots B_0 = 10111011$, with the initial carry $C_0 = 0$. The first 30~$\mu$s correspond to the initialization phase, during which the intermediate and output memristors are programmed to the LRS states. The subsequent waveform represents the 19 computational steps of the 8-bit implementation.
The least significant bit $S_0$ is generated during 120--150~$\mu$s and evaluates to 0, while $S_1$ and $S_2$ are generated during 180--210~$\mu$s and 240--270~$\mu$s, respectively, and both evaluate to 1. The next bit, $S_3$, is generated during 300--330~$\mu$s and evaluates to 0. Similarly, the higher-order outputs $S_4$, $S_5$, $S_6$, and $S_7$ are generated during 360--390~$\mu$s, 420--450~$\mu$s, 480--510~$\mu$s, and 540--570~$\mu$s, respectively, resulting in 0, 0, 1, and 0. The final carry-out $C_8$ is generated during 480--510~$\mu$s and evaluates to 1.
Thus, the obtained sum is $S_7S_6\ldots S_0=01000110$ with $C_8=1$, which agrees with the expected arithmetic result of the applied input operands. These results confirm the correct functionality of the proposed 8-bit ripple-carry adder and demonstrate the intended overlap of carry and sum computations across successive bit positions.

\subsubsection{Proposed Adder 2}
The simulation results for the proposed 2-bit adder are obtained through one initialization step followed by five computational steps as illustrated in~\Cref{fig:Adder2-bit}. During the initialization interval from 0 to 30~$\mu$s, the intermediate and output memristors are initialized to their required resistance states using the SET operation. The carry-out ($C_2$) is generated in Step~3, corresponding to the time interval 60--90~$\mu$s, while the sum outputs ($S_0$ and $S_1$) are generated in Step~6, corresponding to 150--180~$\mu$s. Thus, the final outputs become available at the end of the sixth step.
The waveform shown in~\Cref{fig:Adder2-bit} corresponds to the input combination $A_1 = 0$, $B_1 = 0$, $A_0 = 1$, $B_0 = 1$, and $C_0 = 0$. The simulation results validate the correct functionality of the proposed 2-bit adder, producing the outputs $S_0 = 0$, $S_1 = 1$, and $C_2 = 0$, which match the expected logical results.

Based on the proposed 2-bit adder structure, an 8-bit ripple carry adder is implemented, and the corresponding simulation waveform is shown in~\Cref{fig:Adder8-bit1} (b). The applied inputs are $A_7A_6\dots A_0 = 10001011$ and $B_7B_6\dots B_0 = 10111011$, with the initial carry $C_0 = 0$. 
The first 30~$\mu$s correspond to the initialization phase, during which the intermediate and output memristors are programmed to their required resistance states. The subsequent waveform represents the 11 computational steps of the 8-bit implementation.
The least significant outputs $S_0$ and $S_1$ are computed simultaneously during 150--180~$\mu$s, where $S_0$ evaluates to 0 and $S_1$ remains 1. The next pair of outputs, $S_2$ and $S_3$, is obtained during 210--240~$\mu$s, where $S_2$ evaluates to 1 and $S_3$ evaluates to 0. Subsequently, $S_4$ and $S_5$ are generated during 270--300~$\mu$s, with both outputs evaluating to 0. Finally, $S_6$ and $S_7$ are obtained during 330--360~$\mu$s. The final carry-out $C_8$ is generated during 240--270~$\mu$s, demonstrating the staggered carry propagation enabled by the proposed 2-bit computation.

The resulting sum is $S_7S_6\ldots S_0=01000110$ with $C_8=1$. These simulation results confirm the correct generation of the sum and carry outputs and demonstrate the intended two-bit-at-a-time carry propagation, thereby validating the functional operation of the proposed 8-bit ripple-carry adder.

\subsection{Simulation Results under Variations}\label{sec:var_cl_sim}
\begin{figure}
    \centering
    \includegraphics[width=1\linewidth]{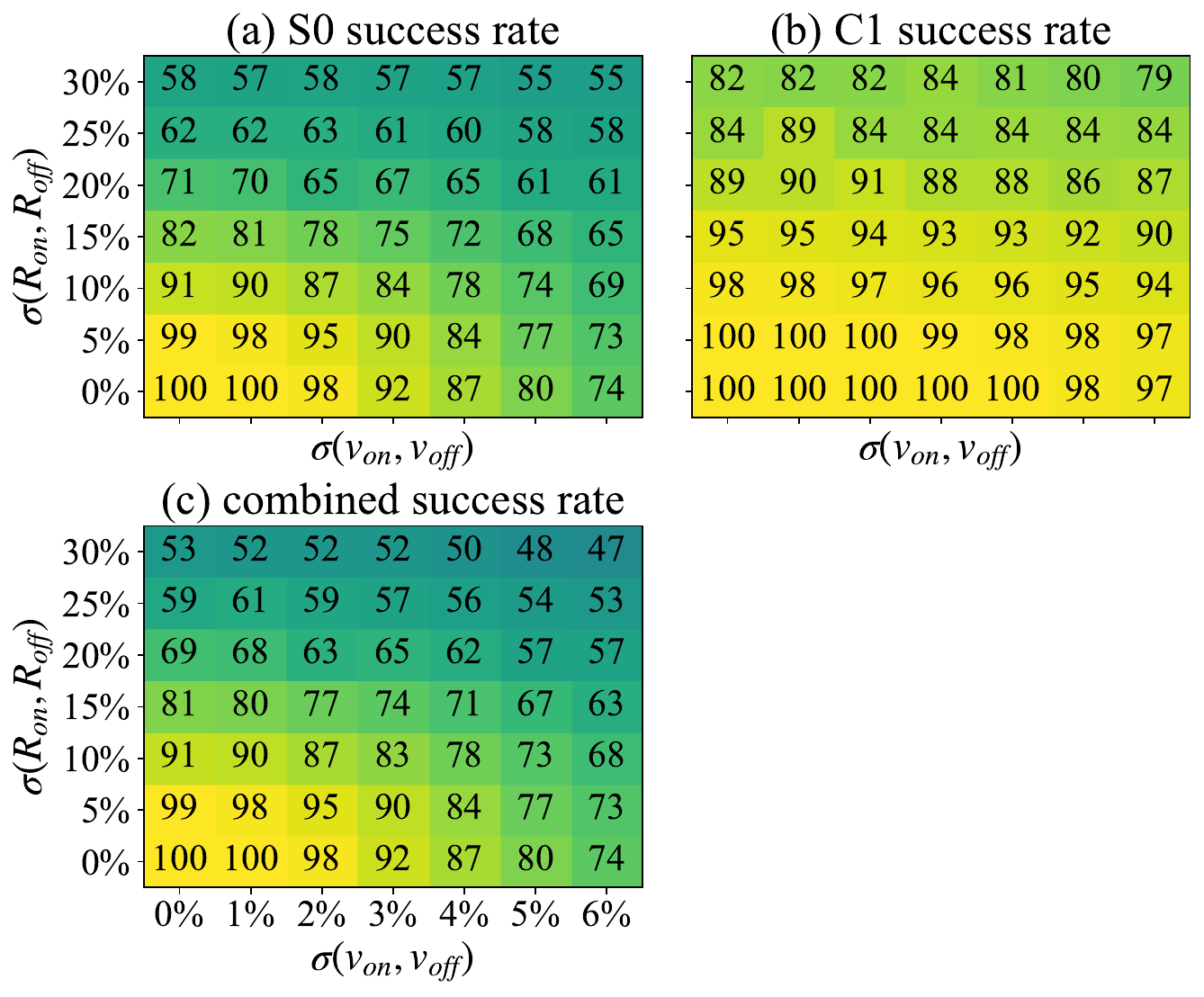}
    \caption{Success rate of the proposed 1-bit adder over resistive state deviations and voltage threshold variation: (a) $S0$ output, (c) $C1$ output, and (d) combined success rate.}
    \label{fig:placeholder1}
\end{figure}

\begin{figure}
    \centering
    \includegraphics[width=1\linewidth]{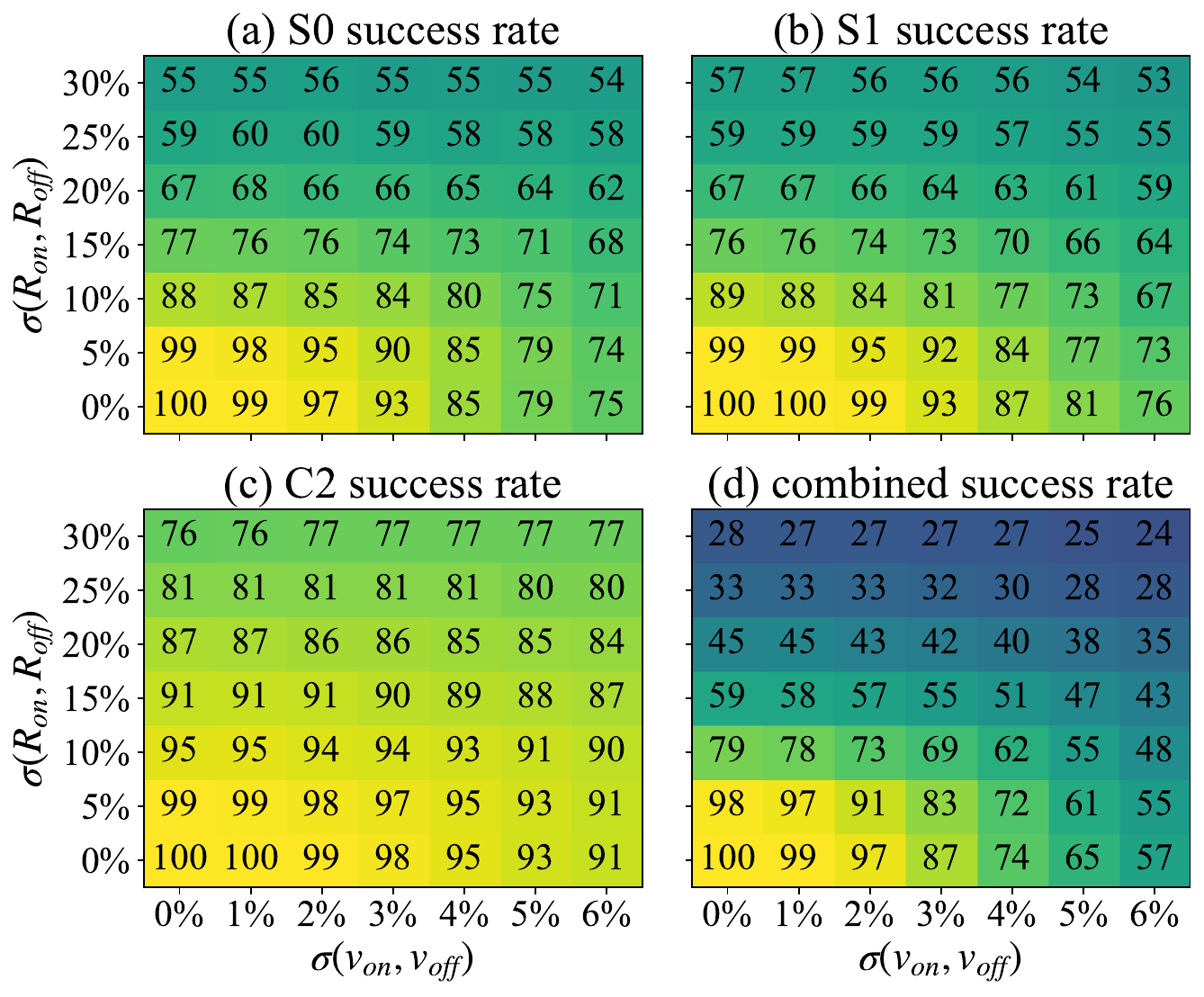}
    \caption{Success rate of the proposed 2-bit adder over resistive state deviations and voltage threshold variation: (a) $S0$ output, (b) $S1$ output, (c) $C2$ output, and (d) combined success rate.}
    \label{fig:placeholder2}
\end{figure}

Memristive devices inherently exhibit non-idealities, including \gls{c2c} and \gls{d2d} variations. Although the proposed architectures implement exact Boolean addition under nominal parameters, these variations can reduce the correctness of their physical memristive realization. Therefore, to evaluate the robustness of the proposed exact adders, simulations were performed using the MemSim+ nominal model with Gaussian-distributed variations applied to the most influential parameters, as these parameters strongly affect the correctness of stateful logic operations.
Specifically, the resistive states ($R_{\mathrm{on}}$ and $R_{\mathrm{off}}$) were varied from 0\% to 30\% in steps of 5\%, while the threshold voltages ($v_{\mathrm{on}}$ and $v_{\mathrm{off}}$) were varied from 0\% to 6\% in steps of 1\%. This asymmetric range was chosen because logic operations are more sensitive to threshold-voltage variation than to resistive-state variation, consistent with similar experiments in the literature~\cite{ Seiler2025IMPLYAdder, Menzel2026}.
This resulted in a total of 49 variation combinations. The correctness probability corresponding to each variation combination is represented using a square map, as shown in~\Cref{fig:placeholder1} and \ref{fig:placeholder2}. The numerical value within each cell indicates the probability of correctness ($P_{\mathrm{correct}}$) for the output specified in the title, while the color intensity provides a visual representation of the same metric.

For the 1-bit adder, the carry output ($C_{1}$) consistently exhibits a higher probability of correctness than the sum output ($S_{0}$). This behavior can be attributed to the shorter computational path required to generate the carry signal, resulting in fewer opportunities for variability-induced errors to accumulate. For resistance-state variations below approximately 10\% and threshold-voltage variations below approximately 2\%, both outputs maintain correctness probabilities close to 100\%, indicating robust operation under moderate device variability. As the variations increase, the correctness gradually decreases, with the degradation being more pronounced for the sum output than for the carry output. Consequently, the overall correctness of the complete adder decreases more rapidly than the correctness of the individual outputs.
A similar trend is observed for the 2-bit adder. The carry output ($C_{2}$) remains the most robust output, while the sum outputs ($S_{0}$ and $S_{1}$) are more sensitive to variability. Compared to the 1-bit adder, the overall correctness decreases more strongly as a result of the larger number of stateful operations involved in the computation. Nevertheless, the results indicate that high correctness probabilities are maintained across a substantial region of the explored variation space, demonstrating that the proposed architecture remains functional under moderate variations.

The heatmaps further show that the probability of correctness decreases with increasing variations in both the resistance states ($R_{\mathrm{on}}$, $R_{\mathrm{off}}$) and the threshold voltages ($v_{\mathrm{on}}$, $v_{\mathrm{off}}$). Interestingly, despite the considerably smaller variation range considered for the threshold voltages (0--6\%) compared to the resistance states (0--30\%), a noticeable reduction in correctness is already observed for relatively small threshold-voltage variations. This indicates that the proposed stateful adders are more sensitive to variations in $v_{\mathrm{on}}$ and $v_{\mathrm{off}}$ than to variations in $R_{\mathrm{on}}$ and $R_{\mathrm{off}}$. Consequently, accurate control of the switching thresholds is particularly important for maintaining reliable operation under the non-ideal characteristics of memristive devices.

Recent experimental studies highlight the reliability limitations of RRAM based stateful logic under intrinsic  variability. Bende et al. reported success rates of approximately 70--80\% for NIMP and 40--60\% for OR, with theoretical upper bounds of approximately 85\% and 70\%, respectively, based on experimentally measured $V_{\mathrm{SET}}$ distributions. Brackmann et al. subsequently demonstrated optimized VCL-OR operations with success rates of 87.6--99\% and identified access-transistor gate voltage and Joule heating as critical factors affecting switching reliability. These results highlight that Boolean correctness does not necessarily guarantee error-free physical execution. Accordingly, our variation analysis does not characterize the proposed adders as approximate. Instead, it evaluates the robustness of their exact Boolean functionality under \gls{c2c} and \gls{d2d} variations. Moreover, the high degree of parallelism and short sequential computation path help limit error accumulation.

\section{Comparison and Discussion}\label{sec:comp}
This section compares the proposed adders with ~\gls{soa} memristive adders in terms of latency, area, and energy consumption. Access transistors are excluded from the area comparison because they are inherent to the 1T–1R cell and can be integrated beneath the crossbar using~\gls{beol}-compatible integration. Owing to the nonvolatile nature of memristors, their static power consumption is negligible~\cite{NanditMagic}. Therefore, the reported energy accounts for initialization and computational events. Since the simulations use a model based on discrete memristive devices, the reported latency and energy may also include associated parasitic effects. A direct comparison with conventional CMOS adders is not considered strictly equivalent because the two approaches rely on fundamentally different device technologies.

\begin{table*}[t]
\centering
\caption{Comparative evaluation of SoA and proposed memristive adders in terms of latency (number of steps), area (number of memristors and resistors), and energy consumption. Imp.1 and Imp.2 quantify the percentage reduction achieved by Proposed Adder 1 and Proposed Adder 2, respectively.}
\label{tab:adder_comparison}
\scriptsize
\renewcommand{\arraystretch}{1.15}
\setlength{\tabcolsep}{2.5pt}
\renewcommand{\arraystretch}{1.05}
\resizebox{\textwidth}{!}{%
\begin{tabular}{|l|c|cc|c|ccc|c|ccc|c|cccc|}
\hline
\multirow{1}{*}{\textbf{Adder}}
& \multicolumn{4}{c|}{\textbf{N-bit}}
& \multicolumn{4}{c|}{\textbf{8-bit}}
& \multicolumn{4}{c|}{\textbf{64-bit}}
& \multicolumn{4}{c|}{\textbf{Energy per bit}}

\\
\cline{2-17}

& \textbf{Latency}
& \textbf{Area}
& 
& \textbf{Energy}
& \textbf{Latency}
& \textbf{Imp.1}
& \textbf{Imp.2}
& \textbf{Area}
& \textbf{Latency}
& \textbf{Imp.1}
& \textbf{Imp.2}
& \textbf{Area}
& \textbf{Init. Mem.}
& \textbf{Init.}
& \textbf{Comp.}
& \textbf{Overall}

\\

& \textbf{\#Steps}
& \textbf{\#Mem}
& \textbf{\#Res}
& \textbf{($\mu$J)}
& \textbf{\#Steps}
& \textbf{(\%)}
& \textbf{(\%)}
& \textbf{(\#Mem+\#Res)}
& \textbf{\#Steps}
& \textbf{(\%)}
& \textbf{(\%)}
& \textbf{(\#Mem+\#Res)}
& \textbf{\#, (V)}
& \textbf{($\mu$J)}
& \textbf{($\mu$J)}
& \textbf{($\mu$J)}

\\
\hline

\multicolumn{16}{c}{\textbf{IMPLY-based Adder}}
\\
\hline

Serial~\cite{Seiler2025IMPLYAdder}
& $18N$
& $2N+4$
& 1
& 3.65*N
& 144
& 86.80\%
& 91.70\%
& $20+1R$
& 1152
& 88.60\%
& 94.10\%
& $132+1R$
& 3
, $-3.1$
& 0.13
& 3.52
& 3.65

\\

Parallel~\cite{35_Karimi}
& $5N+18$
& $4N+1$
& $N$
& 1.18*N
& 58
& 67.20\%
& 79.30\%
& $33+8R$
& 338
& 61.20\%
& 79.90\%
& $257+64R$
& 2
, $-1.3$

& 0.05
& 2.94
& 2.99
\\

Semi-parallel~\cite{36_Rohani_Semi-parallel}
& $17N$
& $2N+3$
& 2
& 2.99*N
& 136
& 86.00\%
& 91.20\%
& $19+2R$
& 1088
& 88.00\%
& 93.80\%
& $131+2R$
& 2
, $-1.3$
& 0.05
& 1.13
& 1.18

\\

\hline
\multicolumn{16}{c}{\textbf{MAGIC-based Adder}}
\\
\hline

Scheme 1~\cite{Scheme2}
& $15N+1$
& $22N-3$
& 0
& 9.22*N
& 121
& 84.30\%
& 90.10\%
& 173
& 961
& 86.40\%
& 92.90\%
& 1405
& $6\times4$, 1.65
& 8.46
& 0.75
& 9.22

\\

Scheme 2~\cite{Scheme2}
& $10N+3$
& $13N-3$
& 0
& 5.47*N
& 83
& 77.10\%
& 85.50\%
& 101
& 643
& 79.60\%
& 89.40\%
& 829
& 12
, 1.65
& 4.99
& 0.48
& 5.47

\\

SIMPLER~\cite{SIMPLER}
& $12N+1$
& $14N+1$
& 0
& 3.73*N
& 97
& 80.40\%
& 87.60\%
& 113
& 769
& 83.00\%
& 91.20\%
& 897
& 12
, 1.65
& 3.29
& 0.44
& 3.73

\\

MFA~\cite{NanditMagic}
& $7N+4$
& $16N$
& 0
& 7.54*N
& 60
& 68.30\%
& 80.00\%
& 128
& 452
& 71.00\%
& 85.00\%
& 1024
& 17
, 1.65
& 7.04
& 0.49
& 7.54

\\
\hline
NIMP-OR~\cite{NIMP_OR}
& $7N+1$
& $7N+3$
& 0
& NA  
& 57
& 66.70\%
& 78.90\%
& 59
& 449
& 70.80\%
& 84.90\%
& 451
& 7, Vrest

& NA
& NA
& NA

\\

FELIX~\cite{gupta2018felix}
& $4N+3$
& $6N+1$
& 0
& NA
& 35
& 45.70\%
& 65.70\%
& 49
& 259
& 49.40\%
& 73.70\%
& 385
& 2, Vset(2, Vreset)
& NA
& NA
& NA
 
\\

\hline

\textbf{Proposed Adder 1}
& $2N+3$
& $7N+1$
& 0
& 2.31*N
& 19
& 0.00\%
& 36.80\%
& 57
& 131
& 0.00\%
& 48.10\%
& 449
& 5
, 1.65
& 2.18
& 0.13
& 2.31

\\

\textbf{Proposed Adder 2}
& $N+4$
& $7N+1$
& 0
& 2.27*N
& 12
& $-58.3\%$
& 0.00\%
& 57
& 68
& $-92.6\%$
& 0.00\%
& 449
& 5
, 1.65
& 2.18
& 0.09
& 2.27
 
\\

\hline
\end{tabular}%
}
\vspace{1mm}

\footnotesize

\textit{Note: 1} Energy values were obtained from SPICE simulations using $V_\mathrm{set}=1.65$ V and $V_\mathrm{reset}=-0.8$ V for initialization, $V_\mathrm{nor}=V_\mathrm{not}=1.5$ V for MAGIC, and $V_\mathrm{imp}=2.5$ V, $V_\mathrm{cond}=2$ V, and $R_G=380~\Omega$ for IMPLY.
\textit{Note 2:} \textit{Init. Mem.} denotes the number of memristors initialized in the first step before the computation begins.
\textit{Note 3:} ``NA'' indicates that the energy could not be reproduced using the adopted memristor technology.

\label{tab:comp}
\end{table*}

\begin{figure}[t]
\centering
\includegraphics[width=1\columnwidth]{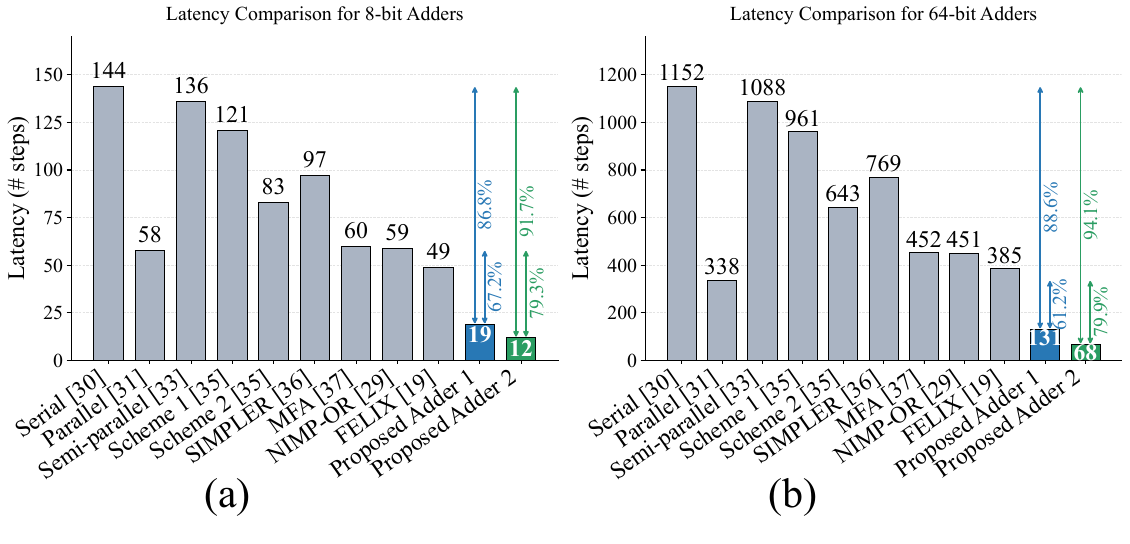}
\caption{Latency comparison of SoA and proposed IMC adders for (a) 8-bit and (b) 64-bit addition, highlighting the minimum and maximum latency reductions achieved by the proposed adders.
}
\label{fig:barLatency}

\end{figure}

\subsection{Comparison with SoA Adders}\label{sec:SoA_compare}

\Cref{tab:comp} compares the proposed adders with representative \gls{soa} memristive adders in terms of latency, area, and energy, reporting analytical $N$-bit characteristics and quantitative results for 8-bit and 64-bit implementations.~\Cref{fig:barLatency} visualizes the latency reductions achieved by the proposed designs at both operand widths, highlighting the minimum and maximum improvements over the evaluated baselines.

The analytical expressions highlight the scalability of the proposed architectures: Proposed Adder~1 has a latency of $2N+3$ steps, whereas Proposed Adder~2 requires only $N+4$ steps, providing approximately a twofold reduction in asymptotic latency. For 8-bit addition, Proposed Adder~1 reduces latency by 67.2\%–86.8\% relative to the considered IMPLY-based designs and by 68.3\%–84.3\% relative to the considered MAGIC-based designs. Proposed Adder~2 achieves greater reductions of 79.3\%–91.7\% and 80.0\%–90.1\%, respectively. Compared with NIMP-OR and FELIX, Proposed Adder~2 reduces latency by 78.9\% and 65.7\%, respectively. The advantage is maintained for wider operands, with Proposed Adder~2 achieving up to 94.1\% lower latency for 64-bit addition among the evaluated designs. These results demonstrate that the proposed architectures substantially reduce  latency across operand widths and stateful logic approaches.

The area results show a complementary trade-off. IMPLY-based designs generally use fewer memristors but require additional resistive elements, which are reported separately because no direct memristor-equivalent mapping is available. MAGIC-based designs require substantially more memristors, while NIMP-OR and FELIX require $2$ more and $N$ fewer memristors than the proposed adders, respectively. Thus, the proposed architectures provide a moderate memristor count while substantially reducing computational latency.

Energy consumption is evaluated separately for initialization and computation to characterize their respective contributions to overall energy consumption. Previous work has shown that initialization can dominate the energy consumption of MAGIC-based designs~\cite{singh2023should}. The same trend is observed for the proposed adders, as both approaches require initialization to the LRS, with each SET operation consuming approximately $0.437~\mu J$ under the adopted device model. Consequently, the number of initialized memristors is a key determinant of overall energy. Compared with the evaluated MAGIC-based designs, the proposed adders reduce overall energy by approximately 38\%–75\%, depending on the baseline. In contrast, the evaluated IMPLY-based designs initialize memristors to the HRS using RESET operations, each consuming approximately $0.043~\mu J$, resulting in lower initialization energy and making computation the dominant energy contribution. Under the adopted technology, both proposed adders consume less overall energy than the evaluated IMPLY-based designs, except for the semi-parallel IMPLY adder. Energy values are unavailable for NIMP-OR and FELIX because their operations could not be reproduced using the adopted device model. Therefore, the energy comparison is limited to designs that can be evaluated under the considered technology, and the reported energy values and relative savings should not be interpreted as technology-independent.

\subsection{Discussion}\label{sec:discussion}
This section discusses key practical considerations and limitations of the proposed memristive adder designs. We first discuss approaches to improving logic fidelity, followed by the impact of circuit–technology co-design, memristor programming, and variability. These factors play a crucial role in determining the robustness, and real-world applicability of the proposed approach.

\begin{figure}[t] 
\centering
\includegraphics[width=1\columnwidth]{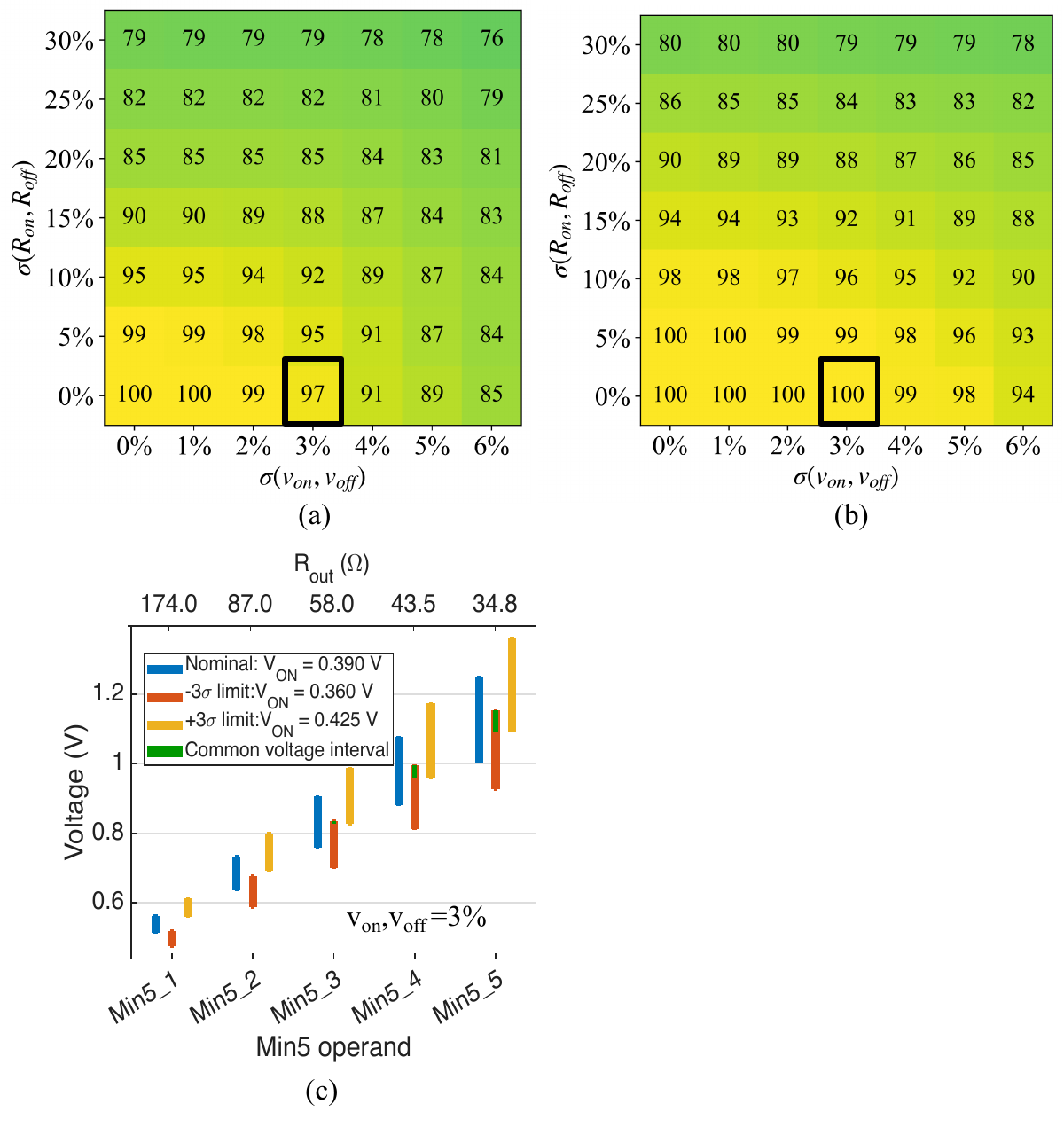}
\caption{Improvement in success rate from (a) $\mathrm{Min5}$ to (b) $\mathrm{Min5\_3}$ under the variations. (c) quantitative evaluation under 3\% threshold-voltage variation and 0\% resistance-state variation.}

\label{fig:MultiOutput}
\end{figure}

\begin{figure}[t] 
\centering
\includegraphics[width=0.6\columnwidth]{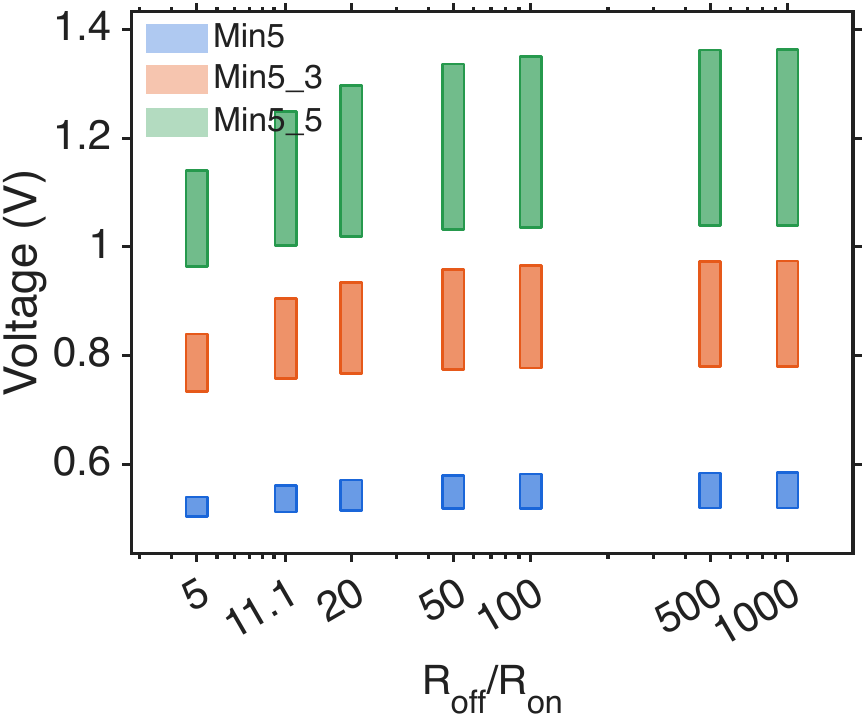}
\caption{Impact of resistance ratio on the operating-voltage margins of $\mathrm{Min5}$, $\mathrm{Min5\_3}$, and $\mathrm{Min5\_5}$.}

\label{fig:Resistanceratio}
\end{figure}
\subsubsection{Improved Logic Fidelity via Voltage Margin Enhancement}\label{sec:Robust}
A wider operating-voltage margin improves tolerance to memristor variations and enhances logic fidelity \cite{park2026step}. Motivated by this finding, we investigate two approaches to improving logic fidelity: increasing the number of parallel outputs and optimizing the resistance ratio.

\Cref{fig:MultiOutput}(c) compares the operating-voltage margins of $\mathrm{Min5\_1}$ through $\mathrm{Min5\_5}$, showing that the margin increases linearly with the number of parallel outputs, as established in \Cref{sec:design_methodology}(A). The impact of the variation conditions on the logic fidelity of $\mathrm{Min5\_1}$ and $\mathrm{Min5\_3}$ is evaluated under the same variations range considered for the proposed adders, as shown in \Cref{fig:MultiOutput}(a) and (b), respectively. For quantitative comparison, 
only threshold-voltage variations of \(\pm3\sigma\) (3\%) are considered,
while resistance-state variations (0\%) are excluded to isolate the effect of threshold-voltage variations and simplify the analysis. These variation conditions correspond to the cases highlighted by the black squares in \Cref{fig:MultiOutput}(a) and (b). The blue curves represent nominal conditions, while the yellow and orange curves indicate the \(+3\sigma\) and \(-3\sigma\) threshold-voltage limits, respectively. The green region denotes the common operating-voltage interval across the considered variation limits, within which 100\% logic fidelity is achieved. No such interval exists for ($\mathrm{Min5\_1}$), preventing 100\% logic fidelity. In contrast, ($\mathrm{Min5\_3}$) exhibits a common operating-voltage interval, within which an operating voltage of 0.83 V is selected, achieving 100\% logic fidelity under the evaluated variation conditions, as shown in \Cref{fig:MultiOutput}(b). These results demonstrate that increasing the number of parallel outputs can improve tolerance to threshold-voltage variations.

\Cref{fig:Resistanceratio} further investigates the effect of the resistance ratio on the operating-voltage margins of ($\mathrm{Min5\_1}$), ($\mathrm{Min5\_3}$), and ($\mathrm{Min5\_5}$). The results show that the operating-voltage margin increases with the resistance ratio. The ratio of 11.1 corresponds to the selected memristor technology. Increasing the resistance ratio can therefore provide an additional means of widening the operating-voltage margin and potentially improving logic fidelity. Together, output parallelism and resistance-ratio optimization through appropriate technology selection represent promising directions for future work to further improve the logic fidelity of the proposed stateful memristive adders.
\subsubsection{Circuit technology co-design}
The design of memristive logic is highly technology-dependent, as key device characteristics (e.g., $R_{\mathrm{on}}$, $R_{\mathrm{off}}$, $v_{\mathrm{on}}$, and $v_{\mathrm{off}}$) vary significantly across different technologies. The proposed design is validated for~\gls{ecm} technology using reported experimental memristive characteristics. For this technology, the input states remain non-destructive for the given operands, enabling successful implementation of the algorithm. However, this behavior is not guaranteed across all memristive technologies; in many cases, input states may be destroyed. In such scenarios, additional computational steps or design modifications would be required to realize the proposed adders.

\subsubsection{Multilevel Memristor programming}\label{sec:MSPVA}
Memristor programming can be performed using either a single programming waveform or an iterative program-and-verify procedure. In single-waveform programming, a predefined voltage waveform, such as a square pulse or voltage ramp, is applied to switch the device between the \gls{lrs} and \gls{hrs}. By controlling the programming conditions, particularly the compliance current, multiple distinguishable LRS levels can be obtained, enabling multilevel resistance states within the \gls{lrs} regime, as demonstrated experimentally in prior works~\cite{CHAI2025168181, Liu_2025, zulfiqar2026energy, wang2026characteristics, prajapati2026validating}. In 1T–1R architectures, the compliance current can be regulated through the gate voltage of the access transistor, providing a practical means of controlling the programmed conductance state. Alternatively, \gls{ispva} and its multilevel extension, M-\gls{ispva}~\cite{perez2021multilevel}, use an iterative program-and-verify process in which programming pulses are applied and the device state is subsequently verified until the desired resistance level is reached. These programming approaches demonstrate the feasibility of intentionally selecting different LRS levels, providing the physical basis for the weighted resistance state exploited in this work.

\subsubsection{Variability}
Memristors exhibit inherent non-idealities, including~\gls{c2c} and~\gls{d2d} variations, whose severity depends on the underlying technology.~\gls{c2c} variations can be effectively mitigated through the above mentioned~\gls{ispva}. In contrast, large~\gls{d2d} variations remain more challenging, although they can be partially alleviated using the same~\gls{ispva} programming techniques. Variations in threshold voltage are particularly critical, as they may induce unintended switching of input states, leading to incorrect computational outcomes. As discussed in \Cref{sec:Robust}, the operating-voltage margin can be increased in two ways: (1) increasing the number of parallel output memristors and (2) selecting a memristor technology with a higher ($R_{\mathrm{off}}/R_{\mathrm{on}}$) ratio. 

\section{CONCLUSION}\label{sec:conclusion}
This work presented two low-latency stateful memristive ripple-carry adders that combine novel minority-logic primitives proposed here with partition-based parallel execution. The proposed multi-output minority primitive eliminates additional copy operations while increasing the operating-voltage margin. The weighted dual-output five-input minority primitive exploits distinguishable low-resistance states to compute the complemented carry of a two-bit adder in a single operation, thereby reducing sequential carry-propagation latency. The resulting architectures achieve latencies of (2N+3) and (N+4) steps, respectively, with a memristor count of (7N+1) for an  (N)-bit addition.

Compared with the evaluated~\gls{soa} memristive adders, the proposed architectures achieve up to 91.7\% and 94.1\% lower latency for 8-bit and 64-bit addition, respectively.
Circuit-level LTspice simulations using  MemSim+ model, fitted to experimentally measured electrochemical metallization memristor characteristics, validate the nominal functionality of both architectures. Variation analysis shows that carry outputs are generally more robust than sum outputs and also highlights the sensitivity of logic fidelity to switching-threshold variations. 
The results demonstrate that the operating-voltage margin can be improved by increasing the number of parallel output memristors in the minority primitive or by selecting a technology with a higher ($R_{\mathrm{off}}/R_{\mathrm{on}}$) ratio. 
\section*{Acknowledgement}
This work was supported by the German Research Foundation (DFG) under Project 550835853 and Hector Stiftung.

\bibliographystyle{setups/unsrt2authabbrvpp}    
\bibliography{references}

@article{35_Karimi,
author = {Karimi, Ahmad and Rezai, Abdalhossein},
year = {2018},
month = {09},
pages = {},
title = {Novel design for a memristor-based full adder using a new IMPLY logic approach},
volume = {17},
journal = {Journal of Computational Electronics},
doi = {10.1007/s10825-018-1198-5}
}

@INPROCEEDINGS{31_SemiSerial,
  author={TaheriNejad, N. and Delaroche, T. and Radakovits, D. and Mirabbasi, S.},
  booktitle={2019 17th IEEE International New Circuits and Systems Conference (NEWCAS)}, 
  title={A Semi-Serial Topology for Compact and Fast IMPLY-based Memristive Full Adders}, 
  year={2019},
  volume={},
  number={},
  pages={1-4},
  doi={10.1109/NEWCAS44328.2019.8961312}}

@ARTICLE{36_Rohani_Semi-parallel,
  author={Ganjeheizadeh Rohani, Shokat and Taherinejad, Nima and Radakovits, David},
  journal={IEEE Transactions on Very Large Scale Integration (VLSI) Systems}, 
  title={A Semiparallel Full-Adder in IMPLY Logic}, 
  year={2020},
  volume={28},
  number={1},
  pages={297-301},
  doi={10.1109/TVLSI.2019.2936873}}

@article{47_Siemon2019,
  author    = {A. Siemon and R. Drabinski and M. J. Schultis and 
               X. Hu and E. Linn and A. Heittmann and 
               R. Waser and D. Querlioz and S. Menzel and 
               J. S. Friedman},
  title     = {Stateful Three-Input Logic with Memristive Switches},
  journal   = {Scientific Reports},
  year      = {2019},
  volume    = {9},
  number    = {1},
  pages     = {14618},
  month     = oct,
  doi       = {10.1038/s41598-019-51039-6},
  url       = {https://doi.org/10.1038/s41598-019-51039-6},
  issn      = {2045-2322}
}

@ARTICLE{23_TaheriNejad2021SIXOR,
  author={TaheriNejad, Nima},
  journal={IEEE Transactions on Very Large Scale Integration (VLSI) Systems}, 
  title={SIXOR: Single-Cycle In-Memristor XOR}, 
  year={2021},
  volume={29},
  number={5},
  pages={925-935},
  doi={10.1109/TVLSI.2021.3062293}}

@article{45_Jiang2023,
  author    = {Meiqi Jiang and Jingru Sun and Chunhua Wang and 
               Ziyao Liao and Yichuang Sun and Qinghui Hong and 
               Jiliang Zhang},
  title     = {An efficient memristive alternating crossbar array and the design of full adder},
  journal   = {Nonlinear Dynamics},
  year      = {2023},
  volume    = {111},
  number    = {21},
  pages     = {20331--20345},
  month     = nov,
  doi       = {10.1007/s11071-023-08887-9},
  url       = {https://doi.org/10.1007/s11071-023-08887-9},
  issn      = {1573-269X}
}

@ARTICLE{NIMP_OR,
  author={Hoffer, Barak and Rana, Vikas and Menzel, Stephan and Waser, Rainer and Kvatinsky, Shahar},
  journal={IEEE Transactions on Electron Devices}, 
  title={Experimental Demonstration of Memristor-Aided Logic (MAGIC) Using Valence Change Memory (VCM)}, 
  year={2020},
  volume={67},
  number={8},
  pages={3115-3122},
  doi={10.1109/TED.2020.3001247}}

@article{Roya2025HighSpeed,
  author    = {R. Rahimi Disfani and N. Taherinejad and M. Valinataj},
  title     = {High-Speed and Low-Cost In-Array Memristive Multiplication using SIXOR and TMSL Logics},
  journal   = {IEEE Transactions on Nanotechnology},
  year      = {2025},
  pages     = {1--12},
  publisher = {IEEE}
}

@inproceedings{Seiler2025IMPLYAdder,
  author    = {F. Seiler and Gulafshan and N. Taherinejad},
  title     = {An Efficient Robust Serial IMPLY-based In-Memristor Adder},
  booktitle = {Proceedings of the IEEE International Conference on Cross-disciplinary Conference on Memory-Centric Computing (CCMCC)},
  year      = {2025},
  pages     = {1--7}
}

@inproceedings{reuben2020MajorityR-V,
  title={A parallel-friendly majority gate to accelerate in-memory computation},
  author={Reuben, John and Pechmann, Stefan},
  booktitle={2020 IEEE 31st International Conference on Application-specific Systems, Architectures and Processors (ASAP)},
  pages={93--100},
  year={2020},
  organization={IEEE}
}

@article{60_cheng2019functional,
  title={Functional demonstration of a memristive arithmetic logic unit (MemALU) for in-memory computing},
  author={Cheng, Long and Li, Yi and Yin, Kang-Sheng and Hu, Si-Yu and Su, Yu-Ting and Jin, Miao-Miao and Wang, Zhuo-Rui and Chang, Ting-Chang and Miao, Xiang-Shui},
  journal={Advanced Functional Materials},
  volume={29},
  number={49},
  pages={1905660},
  year={2019},
  publisher={Wiley Online Library}
}

@article{MemSim+,
 title={Realistic behavioral model for ReRAMs capturing non-idealities},
 author={Gulafshan, Gulafshan and Hu, Hongrong and Raber-Radakovits, David and Vassallo, Luke and Marques, Gabriel Cadilha and Aghassi-Hagmann, Jasmin and Taherinejad, Nima},
 journal={Communications Materials},
 volume={6},
 number={1},
 pages={1--13},
 year={2025},
 publisher={Nature Publishing Group},
 doi={10.1038/s43246-025-00807-1}
}

@ARTICLE{Chua1971MM,
  author={Chua, L.},
  journal={IEEE Transactions on Circuit Theory}, 
  title={Memristor-The missing circuit element}, 
  year={1971},
  volume={18},
  number={5},
  pages={507-519},
  doi={10.1109/TCT.1971.1083337}}

@article{Strukov2008TheMM,
  title={The missing memristor found},
  author={Dmitri B. Strukov and Greg Snider and Duncan R. Stewart and R. Stanley Williams},
  journal={Nature},
  year={2008},
  volume={453},
  pages={80-83}
}

@article{zidan2018future,
  title={The future of electronics based on memristive systems},
  author={Zidan, Mohammed A and Strachan, John Paul and Lu, Wei D},
  journal={Nature electronics},
  volume={1},
  number={1},
  pages={22--29},
  year={2018},
  publisher={Nature Publishing Group UK London}
}

@article{papandroulidakis2017crossbar,
  author    = {Papandroulidakis, Georgios and Vourkas, Ioannis and Abusleme, Angel and Sirakoulis, Georgios Ch. and Rubio, Antonio},
  title     = {Crossbar-Based Memristive Logic-in-Memory Architecture},
  journal   = {IEEE Transactions on Nanotechnology},
  volume    = {16},
  number    = {3},
  pages     = {491--501},
  year      = {2017},
  month     = {May}
}

@article{tolba2019memristor,
  author    = {Tolba, Mohammed F. and Fouda, Mohammed E. and Hezayyin, Haneen G. and Madian, Ahmed H. and Radwan, Ahmed G.},
  title     = {Memristor FPGA IP Core Implementation for Analog and Digital Applications},
  journal   = {IEEE Transactions on Circuits and Systems II: Express Briefs},
  volume    = {66},
  number    = {8},
  pages     = {1381--1385},
  year      = {2019}
}

@article{huang2020global,
  title={Global-gate controlled one-transistor one-digital-memristor structure for low-bit neural network},
  author={Huang, Mingqiang and Zhao, Guangchao and Wang, Xingli and Zhang, Wei and Coquet, Philippe and Tay, Beng Kang and Zhong, Gaokuo and Li, Jiangyu},
  journal={IEEE Electron Device Letters},
  volume={42},
  number={1},
  pages={106--109},
  year={2020},
  publisher={IEEE}
}

@article{yu2023cnn,
  author    = {Yu, Yongbin and Tang, Haowen and Feng, Xiao and Wang, Xiangxiang and Huang, Hang},
  title     = {Design of Multilayer Cellular Neural Network Based on Memristor Crossbar and Its Application to Edge Detection},
  journal   = {Journal of Systems Engineering and Electronics},
  volume    = {34},
  number    = {3},
  pages     = {641--649},
  year      = {2023}
}

@article{horvath2024deep,
  author    = {Horv{\'a}th, Andr{\'a}s and Rajki, Franciska and Ascoli, Alon and Tetzlaff, Ronald},
  title     = {Deep Memristive Cellular Neural Networks for Image Classification and Segmentation},
  journal   = {IEEE Transactions on Nanotechnology},
  pages     = {1--8},
  year      = {2024}
}

@inproceedings{lehtonen2009stateful,
  author    = {E. Lehtonen and M. Laiho},
  title     = {Stateful Implication Logic with Memristors},
  booktitle = {IEEE/ACM International Symposium on Nanoscale Architectures},
  year      = {2009}
}

@article{huang2016reconfigurable,
  author    = {Huang, Peng and Kang, Jinfeng and Zhao, Yudi and Chen, Sijie and Han, Runze and Zhou, Zheng and Chen, Zhe and Ma, Wenjia and Li, Mu and Liu, Lifeng and Liu, Xiaoyan},
  title     = {Reconfigurable Nonvolatile Logic Operations in Resistance Switching Crossbar Array for Large-Scale Circuits},
  journal   = {Advanced Materials},
  volume    = {28},
  number    = {44},
  pages     = {9758--9764},
  year      = {2016}
}

@article{xu2023locally,
  author    = {Xu, Quan and Wang, Yiteng and Iu, Herbert Ho-Ching and Wang, Ning and Bao, Han},
  title     = {Locally Active Memristor-Based Neuromorphic Circuit: Firing Pattern and Hardware Experiment},
  journal   = {IEEE Transactions on Circuits and Systems I: Regular Papers},
  volume    = {70},
  number    = {8},
  pages     = {3130--3141},
  year      = {2023}
}

@article{xu2023hodgkin,
  author    = {Xu, Quan and Wang, Yiteng and Chen, Bei and Li, Ze and Wang, Ning},
  title     = {Firing Pattern in a Memristive Hodgkin–Huxley Circuit: Numerical Simulation and Analog Circuit Validation},
  journal   = {Chaos, Solitons \& Fractals},
  volume    = {172},
  pages     = {113627},
  year      = {2023}
}

@article{wang2023complementary,
  title={Complementary Digital and Analog Resistive Switching Based on {$AlO_x$} Monolayer Memristors for Mixed-Precision Neuromorphic Computing},
  author={Wang, Chengcheng and Chen, Bo and Mei, Junyao and Tai, Lu and Qi, Yueran and Gao, Yuan and Wu, Jixuan and Zhan, Xuepeng and Chen, Jiezhi},
  journal={IEEE Transactions on Electron Devices},
  volume={70},
  number={8},
  pages={4488--4492},
  year={2023},
  publisher={IEEE}
}

@article{guo2023pruning,
  author    = {Guo, Mei and Sun, Yurui and Zhu, Yongliang and Han, Mingqiao and Dou, Gang and Wen, Shiping},
  title     = {Pruning and Quantization Algorithm with Applications in Memristor-Based Convolutional Neural Network},
  journal   = {Cognitive Neurodynamics},
  year      = {2023}
}

@article{xu2023extreme,
  title={Extreme multistability and phase synchronization in a heterogeneous bi-neuron Rulkov network with memristive electromagnetic induction},
  author={Xu, Quan and Liu, Tong and Ding, Shoukui and Bao, Han and Li, Ze and Chen, Bei},
  journal={Cognitive Neurodynamics},
  volume={17},
  number={3},
  pages={755--766},
  year={2023},
  publisher={Springer}
}

@article{borghetti2010logic,
  author  = {J. Borghetti and G. S. Snider and P. J. Kuekes and J. J. Yang and D. R. Stewart and R. S. Williams},
  title   = {Memristive Switches Enable Stateful Logic Operations via Material Implication},
  journal = {Nature},
  volume  = {464},
  pages   = {873--876},
  month   = {April},
  year    = {2010}
}

@article{kvatinsky2014magic,
  title={MAGIC—Memristor-aided logic},
  author={Kvatinsky, Shahar and Belousov, Dmitry and Liman, Slavik and Satat, Guy and Wald, Nimrod and Friedman, Eby G and Kolodny, Avinoam and Weiser, Uri C},
  journal={IEEE Transactions on Circuits and Systems II: Express Briefs},
  volume={61},
  number={11},
  pages={895--899},
  year={2014},
  publisher={IEEE}
}

@inproceedings{gupta2018felix,
  title={Felix: Fast and energy-efficient logic in memory},
  author={Gupta, Saransh and Imani, Mohsen and Rosing, Tajana},
  booktitle={Proceedings of the International Conference on Computer-Aided Design},
  pages={1--7},
  year={2018}
}

@article{zahoor2020resistive,
  title={Resistive random access memory (RRAM): an overview of materials, switching mechanism, performance, multilevel cell (MLC) storage, modeling, and applications},
  author={Zahoor, Furqan and Azni Zulkifli, Tun Zainal and Khanday, Farooq Ahmad},
  journal={Nanoscale research letters},
  volume={15},
  number={1},
  pages={90},
  year={2020},
  publisher={Springer}
}

@article{perez2021multilevel,
  title={Optimization of multi-level operation in RRAM arrays for in-memory computing},
  author={P{\'e}rez, Eduardo and P{\'e}rez-{\'A}vila, Antonio Javier and Romero-Zaliz, Roc{\'\i}o and Mahadevaiah, Mamathamba Kalishettyhalli and P{\'e}rez-Bosch Quesada, Emilio and Rold{\'a}n, Juan Bautista and Jim{\'e}nez-Molinos, Francisco and Wenger, Christian},
  journal={Electronics},
  volume={10},
  number={9},
  pages={1084},
  year={2021},
  publisher={MDPI}
}

@article{Menzel2026,
    author={Bende,Ankit and Singh,Simranjeet and Kumar Jha,Chandan and Storelli,Daniele and Nielinger,Dennis and Drechsler,Rolf and Dittmann,Regina and Menzel,Stephan and Merchant,Farhad and Rana,Vikas},
    year={2026},
    month={06},
    title={Device-to-logic variability propagation in RRAM-based logic-in-memory architectures},
    journal={Neuromorphic Computing and Engineering},
    volume={6},
    number={2},
    pages={024009},
    isbn={26344386},
    language={English},
    url={https://www.proquest.com/scholarly-journals/device-logic-variability-propagation-rram-based/docview/3340869065/se-2},
}

@ARTICLE{NanditMagic,
  author={Kaushik, Nandit and Seiler, Fabian and Amirafshar, Nima and TaheriNejad, Nima and Srinivasu, B.},
  journal={IEEE Journal on Emerging and Selected Topics in Circuits and Systems}, 
  title={High-Speed MAGIC-Based Exact and Approximate Adders for In-Memory Computing}, 
  year={2026},
  volume={},
  number={},
  pages={1-1},
  doi={10.1109/JETCAS.2026.3669637}
  }

@ARTICLE{SIMPLER,
  author={Ben-Hur, Rotem and Ronen, Ronny and Haj-Ali, Ameer and Bhattacharjee, Debjyoti and Eliahu, Adi and Peled, Natan and Kvatinsky, Shahar},
  journal={IEEE Transactions on Computer-Aided Design of Integrated Circuits and Systems}, 
  title={SIMPLER MAGIC: Synthesis and Mapping of In-Memory Logic Executed in a Single Row to Improve Throughput}, 
  year={2020},
  volume={39},
  number={10},
  pages={2434-2447},
  doi={10.1109/TCAD.2019.2931188}}

@ARTICLE{Scheme2,
  author={Talati, Nishil and Gupta, Saransh and Mane, Pravin and Kvatinsky, Shahar},
  journal={IEEE Transactions on Nanotechnology}, 
  title={Logic Design Within Memristive Memories Using Memristor-Aided loGIC (MAGIC)}, 
  year={2016},
  volume={15},
  number={4},
  pages={635-650},
  doi={10.1109/TNANO.2016.2570248}}

@article{CHAI2025168181,
title = {High-performance multi-level memristor based on Ag NPs-doped MXene for reliable artificial synapse},
journal = {Chemical Engineering Journal},
volume = {522},
pages = {168181},
year = {2025},
issn = {1385-8947},
doi = {https://doi.org/10.1016/j.cej.2025.168181},
url = {https://www.sciencedirect.com/science/article/pii/S1385894725090230},
author = {Xiaojie Chai and Zeyu Yan and Miaoru Wang and Jun Jiang and Dingding Suo and Yan Liu and Jianlong Ji and Shengbo Sang}
}

@article{Liu_2025,
doi = {10.1088/1361-6463/ad835e},
url = {https://doi.org/10.1088/1361-6463/ad835e},
year = {2024},
month = {oct},
publisher = {IOP Publishing},
volume = {58},
number = {2},
pages = {025101},
author = {Liu, Chang and Ma, Ying-Jie and Sun, Song and Zhu, Lin and Gao, Li and Lei, Jin and Zi, Tao-Qing and Li, Wei-Ming and Wu, Di and Li, Ai-Dong},
title = {A multilevel resistive switching memristor based on flexible organic–inorganic hybrid film with recognition function},
journal = {Journal of Physics D: Applied Physics}
}

@article{zulfiqar2026energy,
  title={An energy-efficient NbO x/ZrO 2 bilayer memristor enabling low-voltage multilevel switching for neuromorphic computing},
  author={Zulfiqar, Muhammad Wajid and Nisar, Sobia and Zulfiqar, Rimsha and Ahmad, Muneeb and Rabeel, Muhammad and Ghazanfar, Hammad and Wabaidur, Saikh Mohammad and Rasheed, Aamir and Kim, Honggyun and Dastgeer, Ghulam and others},
  journal={Journal of Materials Chemistry C},
  volume={14},
  number={15},
  pages={6458--6469},
  year={2026},
  publisher={Royal Society of Chemistry}
}

@article{wang2026characteristics,
  title={Characteristics of multi-level resistance states in hafnium oxide-based nonvolatile memristors},
  author={Wang, You and Zhou, Jiacheng and Huang, Chunwei and Yu, Weidong and Hui, Wu and Lin, Shizhe and Tian, Nan and Li, Qixin and Zhang, Baolin},
  journal={Nano Express},
  year={2026}
}

@incollection{prajapati2026validating,
  title={Validating the Multilevel Switching of Memristor Device in a Simulative Framework for Circuit Implementation with Empirical Measurement},
  author={Prajapati, Shivani and Tripathi, Priyanka and Dutta, Koushik},
  booktitle={Next-Generation High-Speed Electronics and Optoelectronics: Volume 1},
  pages={259--275},
  year={2026},
  publisher={Springer}
}

@article{kim2019family,
  title={A family of stateful memristor gates for complete cascading logic},
  author={Kim, Kyung Min and Williams, R Stanley},
  journal={IEEE Transactions on Circuits and Systems I: Regular Papers},
  volume={66},
  number={11},
  pages={4348--4355},
  year={2019},
  publisher={IEEE}
}

@misc{Manipatruni2021Majority,
  author       = {Sasikanth Manipatruni and Yuan-Sheng Fang and Robert Menezes
                  and Rajeev Kumar Dokania and Gaurav Thareja
                  and Ramamoorthy Ramesh and Amrita Mathuriya},
  title        = {Low Power Ferroelectric Based Majority Logic Gate Adder},
  number       = {US10944404B1},
  nationality  = {United States},
  year         = {2021},
  month        = mar,
  day          = {9},
  assignee     = {Kepler Computing Inc.}
}

@article{park2026step,
  author  = {Park, Jinwoo and Lee, Jungjin and Youn, Sangwook
             and Kim, Hyungjin},
  title   = {Step-Efficient Parallel Implementation of
             {n}-bit Full Adders Using Stateful Logic
             in Memristor Crossbar Arrays},
  journal = {Advanced Intelligent Systems},
  volume  = {8},
  number  = {2},
  year    = {2026},
  doi     = {10.1002/aisy.202501001}
}

@article{singh2023should,
  title={Should we even optimize for execution energy? rethinking mapping for magic design style},
  author={Singh, Simranjeet and Jha, Chandan Kumar and Bende, Ankit and Thangkhiew, Phrangboklang Lyngton and Rana, Vikas and Patkar, Sachin and Drechsler, Rolf and Merchant, Farhad},
  journal={IEEE Embedded Systems Letters},
  volume={15},
  number={4},
  pages={230--233},
  year={2023},
  publisher={IEEE}
}
\begin{IEEEbiography}[{\includegraphics[width=1.1in,height=1.25in,clip,keepaspectratio]
{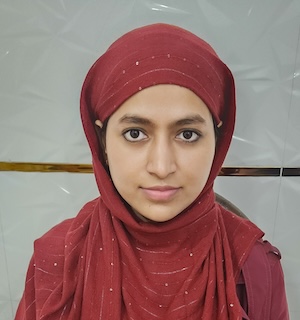}}]{Gulafshan} received her B.Tech. degree in electronics engineering and M.Tech. degree in electronic circuits and system design
with the Department of Electronics Engineering
both from Aligarh Muslim University (AMU), Aligarh, India, in 2019 and 2021. She is
currently pursuing her PhD in computer engineering at Heidelberg University, Heidelberg, Germany. She won first place in the Sustainability: Digital theme at the KAUST Research Open Week (KROW) program in 2020.
Her research interests include memristor modeling, resstive circuit design, approximate computing, in-memory computing, very-large-scale integration (VLSI) design, and
emerging technologies.

\end{IEEEbiography}
\begin{IEEEbiography}[{\includegraphics[width=1.1in,height=1.25in,clip,keepaspectratio]{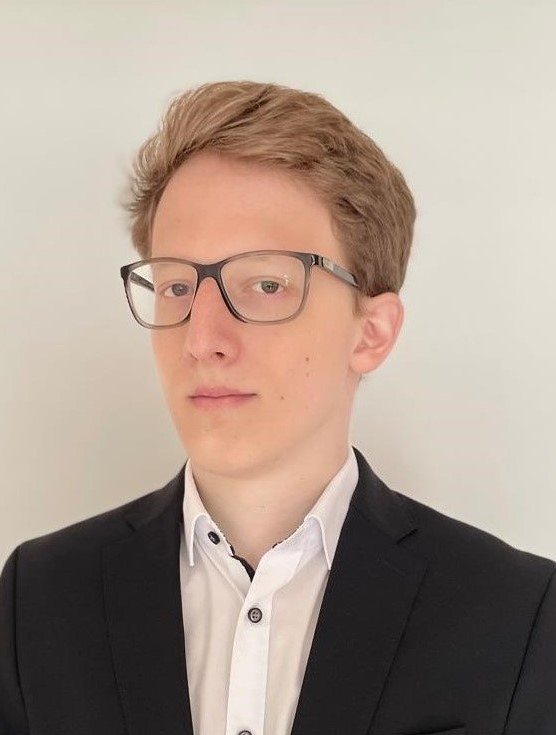}}]{Fabian Seiler} 
received his B.Sc. degree in electrical engineering and information technology in 2023 and his M.Sc. degree in embedded systems in 2025, both from TU Wien, Vienna, Austria. He is currently pursuing his Ph.D. in computer engineering at Heidelberg University, Heidelberg, Germany. His research interests include memristive circuits and systems, in-memory computing, approximate computing, and machine learning. He has published over 10 articles and served as a reviewer in various journals. He received multiple merit scholarships from TU Wien, the Palfinger Elevate Scholarship, and is the winner of the IEEE SMACD 2025 EDA Competition.
\end{IEEEbiography}
\begin{IEEEbiography}
[{\includegraphics[width=1in,height=1.25in,clip,keepaspectratio]{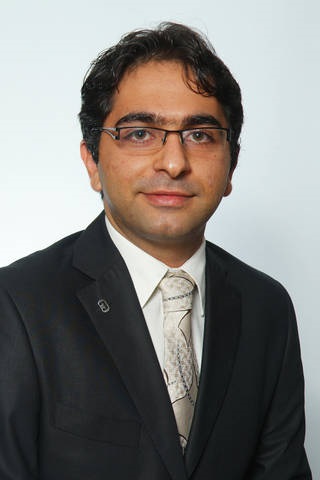}}]{Nima TaheriNejad} (S'08-M'15) 
received his Ph.D. degree in electrical and computer engineering from The University of British Columbia (UBC), Vancouver, Canada, in 2015. He is currently a Full Professor at Heidelberg University, Heidelberg, Germany and affiliated with 
TU Wien, 
Vienna, Austria. 
His research interests include in-memory computing,
cyber-physical and embedded systems, systems-on-chip, memristor-based circuit and systems, self-* systems, and health-care. 
He has published three books, three patents, and more than 100 articles.
He has authored three books, holds three patents, and has published more than 100 articles. He has served as a reviewer, editor, organizer, and chair for numerous journals, conferences, and workshops. His honors include the Best University Booth Award at DATE 2021, first prizes in the 15th Digilent Design Contest (2019) and the Eurolab4HPC Open-Source Hardware Competition (2019), and the Best Teacher and Best Course Awards at TU Wien in 2020.
\end{IEEEbiography}
\end{document}